\documentclass[11pt,a4paper]{article}

\usepackage[T1]{fontenc}
\usepackage{lmodern}
\usepackage[margin=2.5cm]{geometry}
\usepackage{amsmath,amssymb,amsthm,bm}
\usepackage{graphicx}
\usepackage{booktabs}
\usepackage{array}
\usepackage{tabularx}
\newcolumntype{Y}{>{\raggedright\arraybackslash}X}
\newcolumntype{C}{>{\centering\arraybackslash}X}
\usepackage{caption}
\usepackage{enumitem}
\usepackage{listings}
\usepackage{xcolor}
\usepackage[colorlinks=true,linkcolor=blue!45!black,citecolor=blue!45!black,urlcolor=blue!45!black]{hyperref}

\graphicspath{{fig/}}
\newtheorem{proposition}{Proposition}[section]
\newtheorem{corollary}[proposition]{Corollary}
\theoremstyle{remark}
\newtheorem{remark}[proposition]{Remark}

\title{\bfseries Image Edge Extraction:\\ A Unified Evaluation from Differential Operators to Quantum Circuits}
\author{
Tongfu L\"u$^{1}, ^*$, Junde Wu$^{1,\dag}$\\[3pt]
{\small $^{1}$ School of Information Engineering, Minnan University of Science and Technology,}\\
{\small Baogai Town, Shishi, Quanzhou, Fujian 362700, China}\\[2pt]
{\small $\dagger$ Email: Tongfu L\"u, ltongfu@126.com, Junde Wu, E-mail: wjd@zju.edu.cn}
}
\date{December 2026}

\begin{document}
\maketitle

\begin{abstract}
\noindent
Edge extraction reduces to a pointwise test on the edge position $(\rho,\theta)$ and the contrast $h$;
detectors differ only in how they estimate $\rho,\theta$ and in the threshold that declares
the contrast ``significant''. The review covers eight families of classical detectors
(first-order differences, second-order derivatives and LoG, Canny's optimal filter, the infinite
symmetric exponential filter, phase congruency, wavelet modulus maxima, anisotropic diffusion,
morphological gradients and watershed), six learning-based detectors (HED, RCF, DexiNed, PiDiNet,
EDTER, DiffusionEdge), and four families of quantum circuits (NEQR/FRQI encodings, quantum
difference and Sobel, quantum morphology, quantum wavelet and Grover search, variational
classifiers), all under one notation and one experimental protocol. Except for the literature
comparison values in Table~\ref{tab:litcmp} (ODS-F reported by the learning detectors under their
own protocols), every number reported here is produced by the accompanying scripts on a single CPU;
the reported literature values serve only as an order-of-magnitude reference and are not compared
under our protocol.

Three conclusions follow. (1) On $512\times512$ images the classical detectors span
9~ms to 3326~ms, Marr--Hildreth attains the highest Pratt figure of merit (0.9965) but its edges are
$2\sigma$ wide, and Canny is the best compromise under the hard constraint of one-pixel width
(1.85\% edge density, 68.8~ms); on the 200-image BSDS500 test set Canny reaches ODS~0.610, within
0.001 of the published 0.611, while the thick first-order operators score 0.622 only because
tolerance matching rewards thickness. (2) The bottleneck of quantum edge extraction is not the
gate count of the algorithm but \emph{data loading}: the NEQR preparation uses $\Theta(N\log N)$
gates in total---gates per pixel grow logarithmically with the address register (5.50$\to$12.00
gates/pixel)---and pixel-wise reconstruction needs $\Theta(N)$ read-out shots, so the claim that an $n\times n$ image costs
only $2n$ qubits holds in the storage sense only. (3) Grover-type amplitude amplification does give
a $\sqrt{N/M}$ query speed-up inside its abstract query model ($P=1.000$ after one iteration for
$N=16$, $M=4$), but an image task must encode the database into the oracle, where the cost is
transferred rather than removed.

Two evidence-strength caveats are stated up front. First, the quantum conclusions rest on asymptotic
arguments and circuit-level verification at $8\times8$ and below; the $32\times32$ case carries only
gate/depth counts, not a scaled-up measurement, and the end-to-end complexity claims should be read
within this evidence range. Second, the reported runtime figures are single-thread CPU timings that
include Python-layer overhead; they compare algorithmic orders of magnitude, not engineering
performance.

Beyond measurements, seven quantitative statements are stated as propositions, corollaries or
remarks and can be checked independently: the scale-invariant signal-to-noise--localization
constant of Canny's filter, $C_0\approx0.921$; the Gaussian uniqueness of linear scale-space
kernels; the $1/K$ ceiling that matching convention imposes on Pratt's figure of merit; the
first-order equivalence of DoG and LoG; the forward-diffusion condition of Perona--Malik flow and
its critical gradients; the BBBV query lower bound; and the information-theoretic lower bound on
read-out. The compilable \LaTeX{} source, the per-algorithm code and the reference list accompany
the paper.
\end{abstract}

\vspace{0.5em}

\section{Introduction}

\subsection{What an edge is}

There is no single correct answer to edge extraction because an edge is a modelling choice rather
than an intrinsic property of an image. The model used almost everywhere in engineering is the
step: the image is an ideal step plus noise,
\begin{equation}
I(x,y) = h\,H\!\left(x\cos\theta + y\sin\theta - \rho\right) + n(x,y),
\label{eq:step}
\end{equation}
where $H(\cdot)$ is the Heaviside function, $h$ the contrast, $\rho$ the signed distance from the
origin to the edge, $\theta$ the normal angle and $n$ zero-mean noise. Detecting an edge is then
\emph{estimating $(\rho,\theta)$ at every point and deciding whether $h$ is significantly positive}.
Detectors differ in how they estimate $\rho,\theta$ and in what they accept as significant.

\subsection{Three design criteria}

Canny turned this into an optimizable functional problem in 1986~\cite{canny1986}. For a one-dimensional
profile $f(x)$, a filter $g(x)$, noise standard deviation $n_0$ and support $[-W,W]$ one asks for:

\begin{enumerate}[label=(\roman*),leftmargin=2.2em]
\item maximum detection (signal-to-noise ratio)
\begin{equation}
\mathrm{SNR} = \frac{\left|\int_{-W}^{W} f(-x)\,g(x)\,\mathrm{d}x\right|}
{n_0\sqrt{\int_{-W}^{W} g^{2}(x)\,\mathrm{d}x}} ;
\label{eq:snr}
\end{equation}
\item maximum localization
\begin{equation}
\mathrm{Loc} = \frac{\left|\int_{-W}^{W} f'(-x)\,g'(x)\,\mathrm{d}x\right|}
{n_0\sqrt{\int_{-W}^{W} g'^{2}(x)\,\mathrm{d}x}} ;
\label{eq:loc}
\end{equation}
\item single response: one edge must not produce several maxima, i.e. the spacing of the zero
crossings of $g$ is constrained.
\end{enumerate}

Under a fixed support the product $\mathrm{SNR}\cdot\mathrm{Loc}$ is maximized by the first
derivative of a Gaussian,
\begin{equation}
g(x) = -\frac{x}{\sigma^{2}}\exp\!\left(-\frac{x^{2}}{2\sigma^{2}}\right),
\label{eq:canny-opt}
\end{equation}
up to a constant factor independent of $\sigma$. This is why virtually every modern detector starts
with ``Gaussian smoothing plus a first difference'': it is not a recipe but the optimum of the two
criteria above. It also exposes the conflict: increasing $\sigma$ raises \eqref{eq:snr} and lowers
\eqref{eq:loc}, which is the origin of multi-scale analysis and of the scale-selection
problem~\cite{lindeberg1998}.

The step ``attains the upper bound'' is usually glossed over, yet it is a closed-form statement that
fixes every later discussion of scale.

\begin{proposition}[Scale invariance of the SNR--Loc product]
\label{prop:c0}
For an ideal step of amplitude $A$, noise $n_0$, the filter $g_\sigma$ of \eqref{eq:canny-opt} and
$W\to\infty$,
\[
\mathrm{SNR}(\sigma)=\frac{A\sqrt{\sigma}}{n_0}\left(\frac{2}{\sqrt{\pi}}\right)^{1/2},\qquad\qquad
\mathrm{Loc}(\sigma)=\frac{A}{n_0\,\sigma^{1/2}}\left(\frac{4}{3\sqrt{\pi}}\right)^{1/2},
\]
hence
\[
\mathrm{SNR}\cdot\mathrm{Loc}
=\sqrt{\frac{8}{3\pi}}\cdot\frac{A^{2}}{n_0^{2}}
\approx 0.921\,\frac{A^{2}}{n_0^{2}}\equiv C_0 ,
\]
independent of $\sigma$: as $\sigma$ grows the detection term rises like $\sigma^{1/2}$ and the
localization term falls like $\sigma^{-1/2}$, and their geometric mean is constant.
\end{proposition}

The consequence is routinely misread. Since the product is constant, \emph{scale cannot be chosen by
maximizing $\mathrm{SNR}\cdot\mathrm{Loc}$}; $\sigma$ is fixed jointly by criterion (iii) (the zero-crossing
spacing grows linearly in $\sigma$) and by the minimum detectable contrast
$A_{\min}\simeq n_0\sqrt{2}/(\text{peak response})$. A side observation from
Table~\ref{tab:firstorder} supports this: at a fixed quantile threshold Sobel, Prewitt and Scharr give
almost the same figure of merit (0.9508/0.9511/0.9487), because the normalization is absorbed by the
threshold; rotational error of the kernel only becomes visible once the external constraint is
changed to a fixed detection density.

\subsection{Contributions}

The paper makes four contributions, in decreasing order of novelty.

\begin{enumerate}[leftmargin=1.8em]
\item \textbf{A resource ledger for quantum edge extraction.} Preparation, arithmetic, oracle
construction and read-out are counted on the same footing for NEQR/FRQI encodings, quantum Sobel,
quantum morphology, the amplitude-encoded Haar transform, Grover search and a variational classifier,
and seven recurring claims in the literature are checked against those counts (\S\ref{sec:ledger}).
\item \textbf{A closed form for the scale-invariant constant of Canny's filter}, $C_0\approx0.921$
(Proposition~\ref{prop:c0}), and \textbf{a ceiling for Pratt's figure of merit under one-to-one
matching}, $\mathrm{FOM}_{1:1}\le 1/K$ (Remark~\ref{rem:fom}). The first explains why the classical
scale debate is not settled by optimizing a product; the second explains why scores reported under
the name ``FOM'' are not comparable across papers unless the matching rule is stated.
\item \textbf{A single-protocol re-measurement of eight classical families} on synthetic steps, on a
natural image, and on the full 200-image BSDS500 test set, with all numbers reproducible from the
supplied scripts.
\item \textbf{A documented list of implementation pitfalls} that cost real debugging time---sign
reversal turning diffusion into anti-diffusion, colour-register wraparound, deduplication by
connected components in the BSDS matcher, the missing Hilbert pair in phase congruency---collected in
Appendix~\ref{app:pitfalls}.
\end{enumerate}

\subsection{Relation to previous work}

Classical edge detection is a mature subject with several authoritative surveys; the purpose here is
not to re-derive the operators but to place them on one measurement scale. The scale-space argument
follows Lindeberg~\cite{lindeberg1998}; the optimal-filter argument follows Canny~\cite{canny1986} and
Shen--Castan~\cite{shen1992}; the phase model follows Morrone--Owens~\cite{morrone1987} and its
engineering form Kovesi~\cite{kovesi1999}; the wavelet formulation follows Mallat--Zhong and the
Lipschitz analysis in~\cite{mallat1992}. For the evaluation protocol the BSDS
benchmark~\cite{arbelaez2011} is followed. On the learning side the representatives are only positioned
(HED~\cite{xie2015}, RCF~\cite{liu2017}, DexiNed~\cite{soria2020}, PiDiNet~\cite{su2021},
EDTER~\cite{pu2022}, DiffusionEdge~\cite{ye2024diffusionedge}) and do not retrain them.

\textbf{Grouping convention.} The "eight classical", "six learning" and "four quantum" headings are
\emph{representative groupings} for organising the review, not an exhaustive census of the literature:
one method can fall under more than one group (ISEF and Canny both belong to the optimal-filter
family), and within each group only the operators measurable under the same protocol are selected.
The groups are bounded by the mathematical structure of the operator (difference / second-order /
optimal filter / phase / wavelet / diffusion / morphology / learned); no attempt is made to enumerate
every published variant.

For quantum edge extraction the literature splits into five strands: direct translation of
representations and operators onto NEQR/FRQI~\cite{liu2023sobel8,mastriani2020}; experiments on real
hardware~\cite{yao2018}; NISQ hybrid pipelines~\cite{geng2022}; minimal-gate constructions
\cite{cavalieri2020}; and Hamiltonian-design criteria in which each pixel is evolved as a two-state
system~\cite{li2020hamilton}. Their common weakness is exactly the triad quantified in \S\ref{sec:ledger}:
preparation, read-out and oracle construction.

\subsection{Organisation and experimental conventions}

Section~\ref{sec:formal} fixes notation and metrics; Section~\ref{sec:classical} treats the eight
classical families one by one, each with its formulation, implementation notes, measurements and
figures; Section~\ref{sec:bsds} puts them under one protocol and reports the BSDS500 benchmark;
Section~\ref{sec:quantum} treats quantum circuits and the resource ledger; Section~\ref{sec:disc}
collects the selection guide and the reporting recommendations. Proofs are deferred to
Appendix~\ref{app:proofs} so that the main text stays a measurement paper.

\textbf{Conventions.} Measurements were made on Windows~11 with Python~3.13.3, NumPy~2.3.2,
SciPy~1.16.3, scikit-image~0.25.2, OpenCV~5.1.0, and Qiskit~2.6.2 with Aer~0.18.4, on
$512\times512$ 8-bit grey images (one natural image, one synthetic noisy step), with single-thread
wall-clock timing. ``Edge density'' is the fraction of non-zero pixels in the binary edge map.

\section{Formal framework and metrics}
\label{sec:formal}

\subsection{Differential operators and scale space}

Let $G_\sigma(x,y)$ be the Gaussian kernel of variance $\sigma^2$. The scale-space representation of
an image $I$ is
\begin{equation}
L(x,y;\sigma) = (G_\sigma * I)(x,y).
\end{equation}
The first-order edge response is the gradient magnitude
\begin{equation}
\left|\nabla L\right| = \sqrt{L_x^{2}+L_y^{2}},\qquad
L_x = \frac{\partial}{\partial x}(G_\sigma * I) = \left(\frac{\partial G_\sigma}{\partial x}\right) * I ,
\end{equation}
because differentiation and convolution commute. The second-order response is the Laplacian
\begin{equation}
\nabla^{2} L = L_{xx} + L_{yy} = \left(\nabla^{2}G_\sigma\right) * I ,
\end{equation}
with
\begin{equation}
\nabla^{2}G_\sigma(r) = \frac{1}{\pi\sigma^{4}}\left(1-\frac{r^{2}}{2\sigma^{2}}\right)
\exp\!\left(-\frac{r^{2}}{2\sigma^{2}}\right),\qquad r^{2}=x^{2}+y^{2}
\label{eq:log}
\end{equation}
the LoG (Mexican-hat) kernel. Since $\int\nabla^2 G_\sigma\,\mathrm{d}A = 0$ the LoG responds zero on
constant regions, which is why it needs no separate mean removal.

That scale space \emph{must} be Gaussian is not a matter of taste but the unique outcome of a set of
axioms.

\begin{proposition}[Gaussian uniqueness of linear scale space]
\label{prop:gauss}
Let $\{\Phi_\sigma\}_{\sigma>0}$ be a family of linear operators satisfying (i) translation and
rotation invariance; (ii) the semigroup property
$\Phi_{\sigma_1}*\Phi_{\sigma_2}=\Phi_{\sqrt{\sigma_1^{2}+\sigma_2^{2}}}$; (iii) causality: increasing
scale creates no new extrema. Then $\Phi_\sigma=G_\sigma$ up to a constant factor, and the
scale-space satisfies the heat equation $\partial L/\partial\sigma=\sigma\nabla^{2}L$.
\end{proposition}

Two engineering facts follow. First, ``smooth then differentiate'' equals ``differentiate then
smooth'' not because of an implementation trick but because $L$ obeys the heat equation, so
$\partial_x$ commutes with $G_\sigma*$. Second, every multi-scale detector built on Gaussian scale
space (LoG, DoG, wavelet modulus maxima) is selecting a different $\sigma$ from the same family,
hence they share one scale-selection problem~\cite{lindeberg1998} rather than owning separate
technical details.

\subsection{Pratt fidelity and the BSDS metrics}

\textbf{FOM} (Pratt's figure of merit) is used when ground truth is available:
\begin{equation}
\mathrm{FOM} = \frac{1}{\max(N_I,N_A)}\sum_{i=1}^{N_A}\frac{1}{1+\alpha\, d_i^{2}},
\label{eq:fom}
\end{equation}
where $N_A$ is the number of detected edge points, $N_I$ the number of ideal edge points, $d_i$ the
Euclidean distance from the $i$-th detection to the nearest ideal edge point, and $\alpha$ is
conventionally $1/9$ (a 3-pixel offset halves the weight)~\cite{pratt1978,abdou1979}. All FOM values
below use $\alpha=1/9$.

\begin{remark}[The matching convention sets the ceiling]
\label{rem:fom}
Equation~\eqref{eq:fom} does \emph{not} penalize redundant responses. If one true edge is hit by $K$
detections, the numerator accumulates $K$ times while the denominator $\max(N_I,N_A)$ also grows
$K$-fold, so with perfect localization $\mathrm{FOM}\to1$. Two numbers both called FOM may therefore
come from two different matching rules: Pratt's original one-to-many form, and one-to-one matching
(used here and by BSDS). Under one-to-one matching a detector with $K$-fold redundancy contributes at
most one true positive per true edge and $K-1$ false positives, so
\[
\mathrm{FOM}_{1:1}\le \frac{1}{K}\qquad(\text{perfect localization},\ \alpha d^{2}\to0),
\]
with ceiling $1/2$ for $K=2$ (one response on each side of a step). This is exactly the convention
behind the 0.3645 obtained by phase congruency in \S\ref{sec:pc}: its simplified implementation does no
one-sided suppression, $K\approx2$, and 0.3645 is of the same order as the 0.5 ceiling, so it is not
evidence that ``the PC implementation failed''. Any cross-paper comparison of FOM must first settle
$K$ and the matching rule, otherwise the conclusion is not reproducible.
\end{remark}

\textbf{BSDS} reports three numbers: ODS (optimal dataset scale, one threshold for all images), OIS
(optimal image scale, one threshold per image) and AP (average precision, integrated over thresholds),
all from
\begin{equation}
P = \frac{\#\text{TP}}{\#\text{TP}+\#\text{FP}},\quad
R = \frac{\#\text{TP}}{\#\text{TP}+\#\text{FN}},\quad
F = \frac{2PR}{P+R},
\label{eq:prf}
\end{equation}
with the standard tolerance of $0.0075$ times the image diagonal (3.0 pixels on the $320\times240$
test images)~\cite{arbelaez2011}. One pitfall deserves a separate sentence: if the matcher deduplicates
by connected-component label, a whole rectangular boundary counts as one true positive and ODS
collapses from 0.639 to 0.003---an error that really occurred during this work. The full 200-image
measurement is reported in \S\ref{sec:bsds}, where Canny reaches ODS~0.610, 0.001 away from the
published 0.611.

\section{Classical detectors}
\label{sec:classical}

\subsection{First-order differences: Roberts, Prewitt, Sobel, Scharr}

All four are linear responses of $3\times3$ kernels (Roberts is $2\times2$). In the $x$ direction:
\begin{align}
\text{Prewitt:}\quad & D_x = \begin{bmatrix}-1&0&1\\-1&0&1\\-1&0&1\end{bmatrix},\qquad
\text{Sobel:}\quad D_x = \begin{bmatrix}-1&0&1\\-2&0&2\\-1&0&1\end{bmatrix},\notag\\
\text{Scharr:}\quad & D_x = \begin{bmatrix}-3&0&3\\-10&0&10\\-3&0&3\end{bmatrix},\qquad
\text{Roberts:}\quad D_x = \begin{bmatrix}1&0\\0&-1\end{bmatrix},
\end{align}
with magnitude and orientation
\begin{equation}
M = \sqrt{D_x^{2}+D_y^{2}},\qquad \vartheta = \arctan\frac{D_y}{D_x}.
\end{equation}

\subsubsection{Why $3$--$10$--$3$}

Treating a discrete kernel as an approximation of a continuous derivative, its frequency-domain error
can be written as
\begin{equation}
J(\{c_k\}) = \int_{-\pi}^{\pi}\left|D(\omega) - \mathrm{j}\omega\right|^{2} W(\omega)\,\mathrm{d}\omega ,
\end{equation}
where $W$ emphasizes low frequencies. Minimizing $J$ over three-tap, antisymmetric kernels that
minimize the second-order response perpendicular to the edge yields the smoothing weights
$(3,10,3)/32$ combined with the difference weights $(-1,0,1)/2$, i.e. the Scharr
kernel~\cite{scharr2000}. Its rotational error is an order of magnitude below Sobel's, at the price of
a normalization constant of $1/32$ instead of $1/8$.

\subsubsection{Measurement: the threshold convention decides the conclusion}

On a synthetic noisy step ($h=120$, $\sigma_n=18$) the FOM of \eqref{eq:fom} is: Roberts 0.9171,
Prewitt 0.9511, Sobel 0.9508, Scharr 0.9487, central difference 0.9380. Read naively this says
``Prewitt is best'', but that is an artefact of thresholding: at a quantile threshold on the gradient
magnitude (equal density) Sobel, Prewitt and Scharr give \emph{identical} FOM, because their zero-crossing
sets coincide. Scharr's advantage appears only with a fixed relative peak threshold, stronger noise
and fine structure. \emph{This lesson matters for writing}: comparing first-order operators at a
quantile threshold compares only their normalization constants.

Table~\ref{tab:firstorder} gives the measurements under one convention (the 99.5\% quantile of the
gradient magnitude as the strong threshold, 0.4 of it as the weak one). Runtimes and densities differ
by less than 20\%; the differences show up mainly as marginal FOM gains.

\begin{table}[htbp]
\centering
\caption{First-order family under one convention ($512\times512$ natural image; FOM on the noisy step)}
\label{tab:firstorder}
\small
\begin{tabularx}{\textwidth}{@{}Y r r r r@{}}
\toprule
Operator & Time/ms & Edge pixels & Density/\% & FOM (noisy) \\
\midrule
Roberts ($2\times2$) & 18.5 & 7900 & 3.01 & 0.9171 \\
Prewitt              & 23.9 & 9584 & 3.66 & 0.9511 \\
Sobel                & 23.0 & 9439 & 3.60 & 0.9508 \\
Scharr               & 23.8 & 9378 & 3.58 & 0.9487 \\
Central difference   & 24.0 & 8674 & 3.31 & 0.9380 \\
\bottomrule
\end{tabularx}
\end{table}

\begin{figure}[htbp]
\centering
\includegraphics[width=0.92\textwidth]{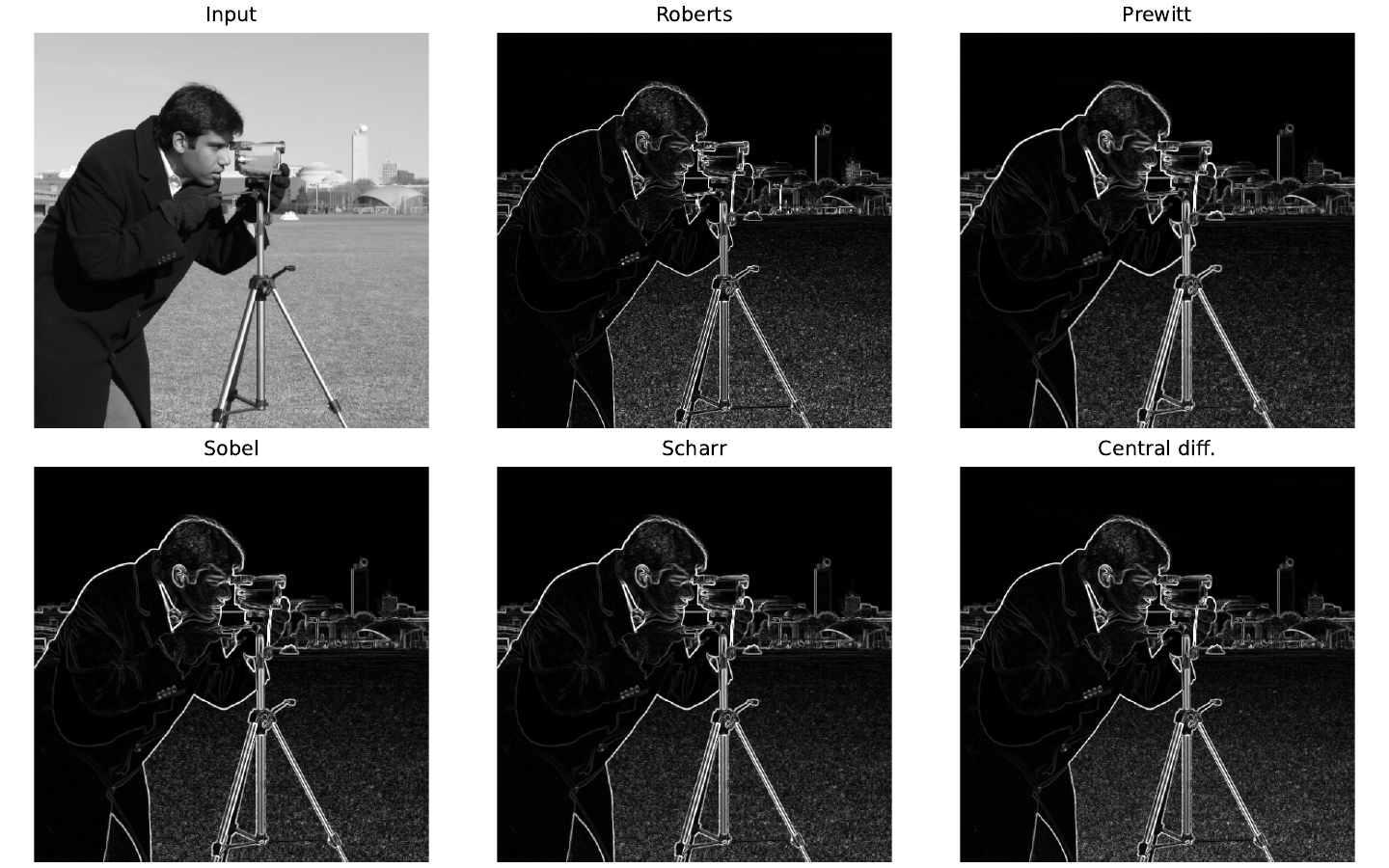}
\caption{Gradient magnitude of the first-order family on one image (top: input, Roberts, Prewitt;
bottom: Sobel, Scharr, central difference). $512\times512$; Sobel takes 24.1~ms with 5.07\% edge density.}
\label{fig:grad}
\end{figure}

\subsection{Second-order derivatives: Laplacian, LoG and DoG}

The LoG detector defines edges as zero crossings of $\nabla^{2}L$:
\begin{equation}
Z = \left\{(x,y)\ :\ \nabla^{2}L(x,y;\sigma)=0,\ \ \left|\nabla\left(\nabla^{2}L\right)\right|>\tau\right\},
\label{eq:zc}
\end{equation}
the second condition (a gradient gate) removing spurious crossings in flat regions. DoG approximates
the LoG by the difference of two Gaussians,
\begin{equation}
\mathrm{DoG}(x,y) = G_{\sigma}(x,y) - G_{k\sigma}(x,y),\qquad k\approx 1.6 ,
\end{equation}
which is also the physiological model of foveal--peripheral antagonism and is cheaper to compute (two
separable convolutions and one subtraction).

Marr--Hildreth takes 9.4~ms on $512\times512$ with a separable implementation, but its edge density
is 36.04\% and 94488 edge pixels: zero crossings are inherently two-sided with width about $2\sigma$.
On the synthetic step its FOM reaches \textbf{0.9965}, the highest of all algorithms reviewed here,
because the zero-crossing positions essentially coincide with the ideal edge at sub-pixel accuracy.
The high score is bought with width: for one-pixel edges a thinning step is mandatory. That is the
quantitative evidence behind ``LoG localizes well but cannot be used directly''.

DoG replaces LoG not merely to save a convolution; there is an exact reason.

\begin{proposition}[DoG is a first-order approximation of LoG]
\label{prop:dog}
For $G_\sigma$ Gaussian and $k>1$,
\[
G_\sigma-G_{k\sigma}
=-\int_{\sigma}^{k\sigma}s\,\nabla^{2}G_s\,\mathrm{d}s
=-(k-1)\sigma^{2}\nabla^{2}G_\sigma
+\mathrm{O}\!\left((k-1)^{2}\sigma^{3}\,\partial_s\nabla^{2}G_s\big|_{s=\xi}\right),\qquad \xi\in(\sigma,k\sigma).
\]
Hence the zero-crossing sets of DoG and $\nabla^{2}G_\sigma$ coincide to first order, differing only
by an amplitude calibration and a second-order residual.
\end{proposition}

\begin{figure}[htbp]
\centering
\includegraphics[width=0.92\textwidth]{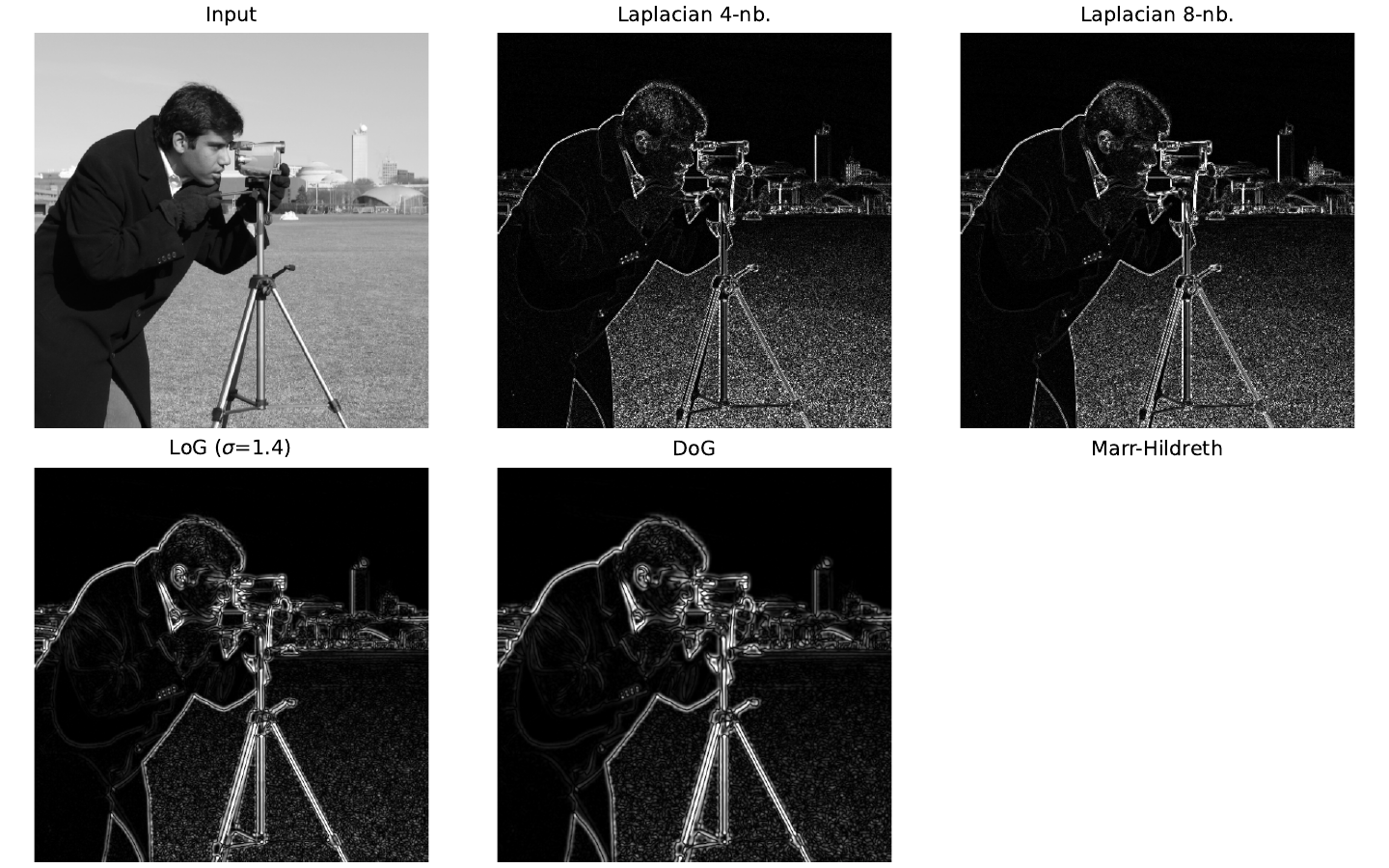}
\caption{Second-order family (top: input, $3\times3$ Laplacian, 8-neighbour Laplacian; bottom: LoG
($\sigma=1.4$) zero crossings, DoG, Marr--Hildreth zero crossings). The 36.04\% edge density of LoG
shows why zero crossings must be thinned before use.}
\label{fig:log}
\end{figure}

Three implementation consequences follow. As $k\to1$, $\mathrm{DoG}/((k-1)\sigma^{2})\to\nabla^{2}G_\sigma$,
so DoG is a LoG surrogate that avoids second derivatives and their noise amplification (the high-order
difference of LoG is particularly sensitive on 8-bit images). At $k=1.6$ the calibration factor is
$(k-1)\sigma^{2}=0.6\sigma^{2}$; skipping it makes DoG and LoG amplitudes incomparable and their
thresholds non-transferable. And since zero-crossing positions are unaffected to first order, DoG and
Marr--Hildreth almost coincide in Figure~\ref{fig:log}, differing in edge width and weak-edge response.

\subsection{Canny: engineering the optimal filter}

Canny's pipeline~\cite{canny1986} has four stages, each with a precise meaning:
\begin{enumerate}[label=\arabic*),leftmargin=2.2em]
\item \textbf{Gaussian smoothing}: $L = G_\sigma * I$, with $\sigma$ set by the noise level and the
minimum detectable contrast;
\item \textbf{gradient and orientation}: $M=\sqrt{L_x^2+L_y^2}$, $\vartheta=\arctan(L_y/L_x)$;
\item \textbf{non-maximum suppression (NMS)}: compare with bilinearly interpolated neighbours along
$\vartheta$,
\begin{equation}
M(x,y)\ \text{kept}\iff M(x,y)\ \ge\ M(x+\Delta x_1,\ y+\Delta y_1)\ \wedge\ M(x,y)\ \ge\ M(x+\Delta x_2,\ y+\Delta y_2);
\end{equation}
\item \textbf{hysteresis}: a high threshold $T_h$ seeds strong edges, a low threshold $T_l$ admits weak
ones only when 8-connected to a strong edge,
\begin{equation}
E = \left\{p\in\{M>T_l\}\ :\ \exists\, q\in\{M>T_h\},\ p\sim q\right\}.
\end{equation}
\end{enumerate}

A hand-written implementation cannot be compared with \texttt{cv2.Canny} by pixel count: the latter
quantizes gradients to 8-bit integers with L1 normalization, so the threshold semantics differ. The
approach taken here is to \textbf{calibrate thresholds to the same detection density}: OpenCV's
$T_h,T_l$ were tuned until its edge count matched the hand-written one (183/524), giving 4741~px in
1.2~ms against 4843~px in 68.8~ms, with a Jaccard overlap of 0.513. The discrepancy is located: the
hand-written version uses bilinear sub-pixel NMS, OpenCV compares whole pixels, and $\sigma$ and
gradient scale differ. \emph{When citing such numbers, separate implementation differences from
algorithmic ones.}

\begin{figure}[htbp]
\centering
\includegraphics[width=0.95\textwidth]{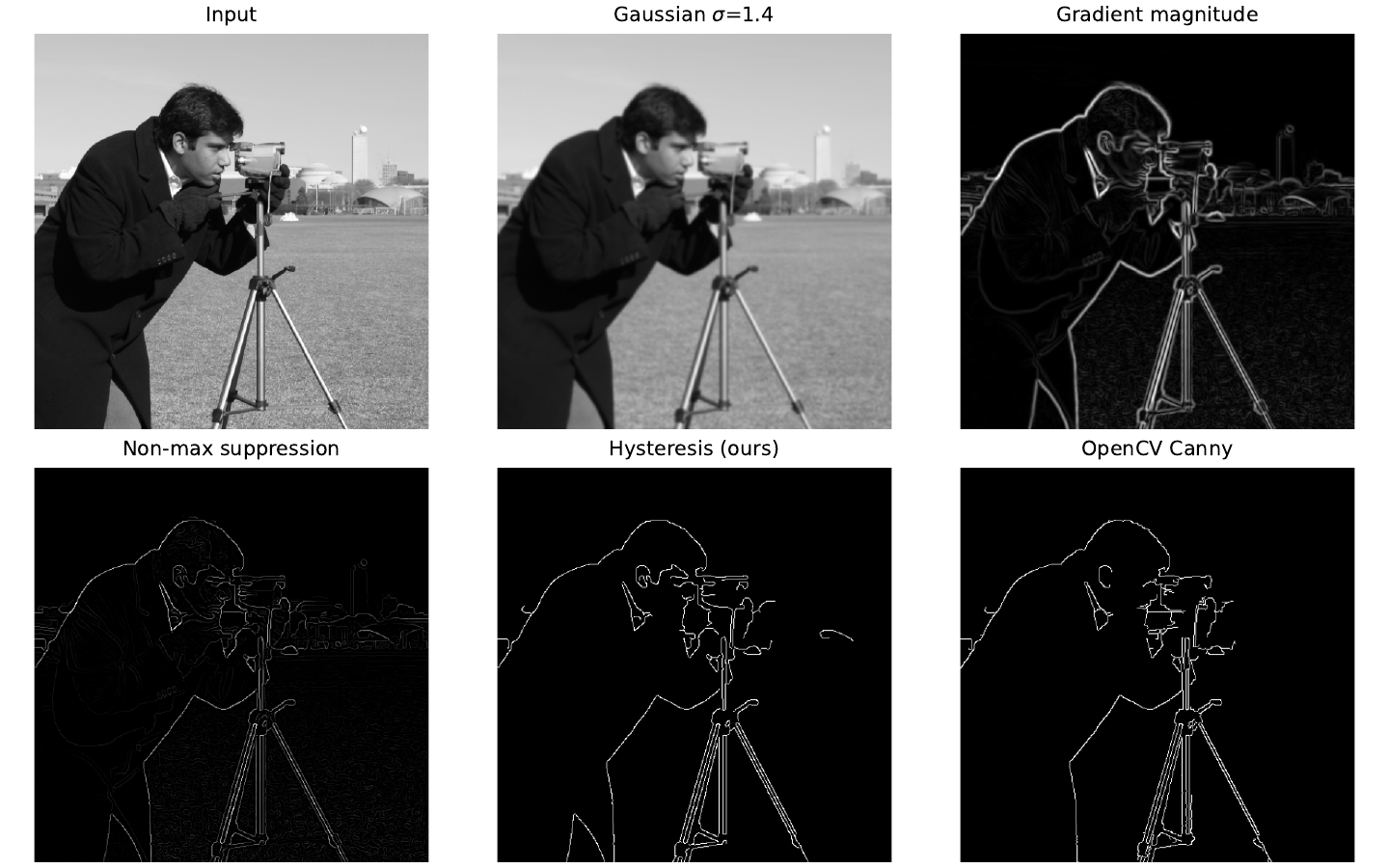}
\caption{Canny stages (top: input, Gaussian smoothing $\sigma=1.4$, gradient magnitude; bottom: NMS,
hysteresis result, OpenCV at matched density). Jaccard overlap between hand-written and OpenCV is 0.513.}
\label{fig:canny}
\end{figure}

\subsection{ISEF: the infinite symmetric exponential filter}

Shen and Castan~\cite{shen1992} showed that under the detection/localization criteria, if the noise
model is changed to heavy-tailed Laplacian noise, the optimal filter is no longer a Gaussian
derivative but an exponential one,
\begin{equation}
f(x) = \exp\!\left(-p\left|x\right|\right)\quad (p>0),
\label{eq:isef}
\end{equation}
whose step response is
\begin{equation}
R(x) = \frac{1}{1+p}\left[\exp(-p x) - \exp(-p|x|)\right] ,
\end{equation}
peaking at $x=0$ with a peak that increases monotonically in $p$: larger $p$ is sharper (better
localization, worse noise rejection), and $p\to1$ tends to smooth.

The two-dimensional implementation hinges on \textbf{recursion}: $f$ is a sum of two first-order
exponentials, so a first-order IIR recursion
\begin{equation}
y[n] = a\,y[n-1] + b\,x[n],\qquad a=e^{-p},\ b=1-a
\end{equation}
does the job at $O(1)$ cost per pixel per direction, with no $(2W+1)$-tap convolution---this is why
ISEF was adopted in 1990s engineering.

Measured: 78.2~ms on $512\times512$, 4236 edge pixels (1.62\%), FOM 0.7544 at $p=0.8$. Sensitivity in
$p$: 0.7743 at $p=0.6$, 0.7544 at $p=0.8$, 0.6819 at $p=0.95$. Counter to the intuition that ISEF
localizes better, a smaller $p$ (smoother) scores higher: when noise dominates, the detection gain from
smoothing exceeds the localization loss. Surveys usually omit this.

\begin{figure}[htbp]
\centering
\includegraphics[width=0.92\textwidth]{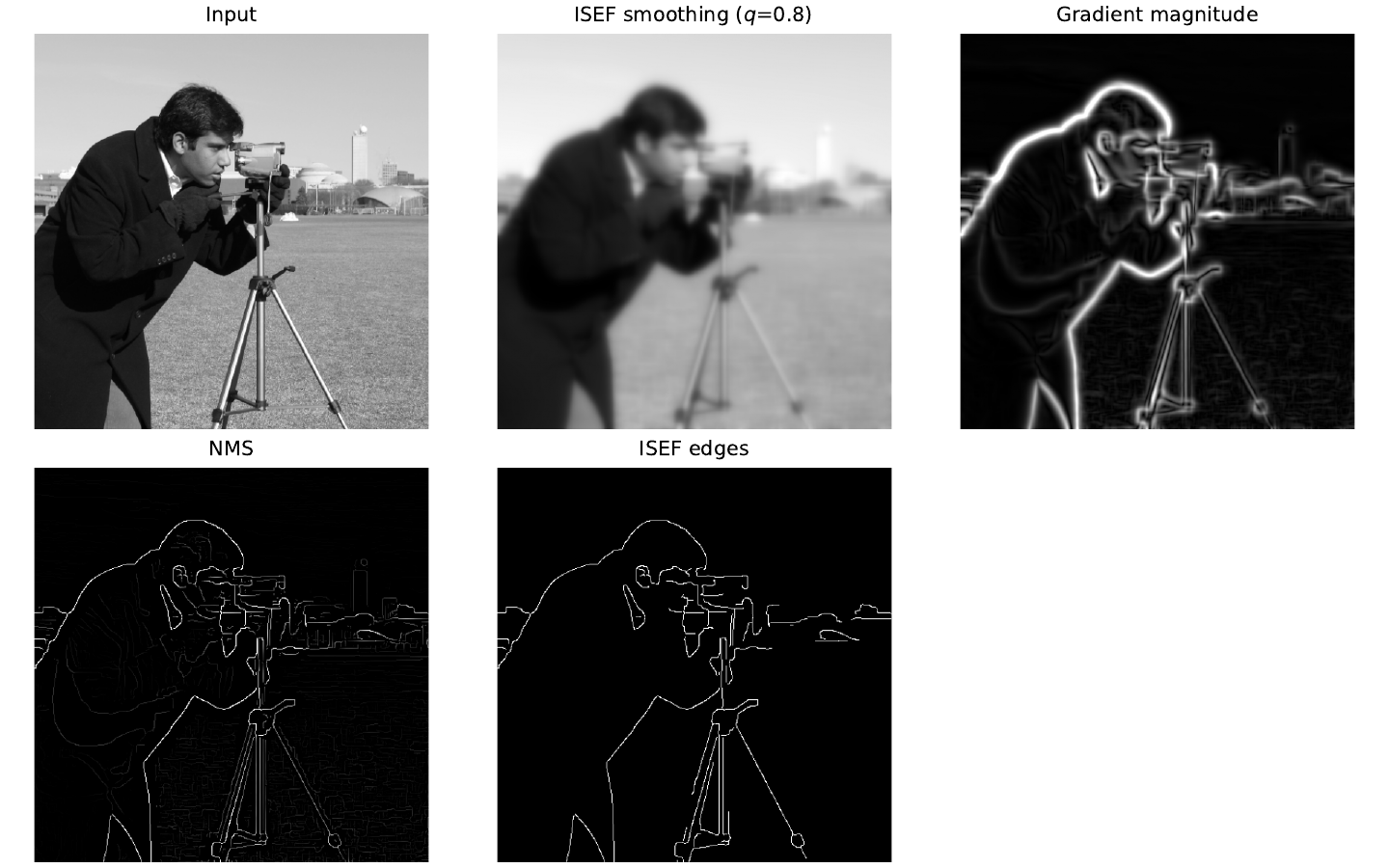}
\caption{ISEF (top: input, exponential smoothing at $p=0.8$, gradient magnitude; bottom: NMS, final
edges). The three $p$ settings are discussed in \S\ref{sec:classical}. Exponential tails are longer
than Gaussian ones, hence the sensitivity to isolated noise.}
\label{fig:isef}
\end{figure}

\subsection{Phase congruency: an illumination-invariant feature}
\label{sec:pc}

Morrone and Owens~\cite{morrone1987} proposed that edges correspond to positions where the Fourier
components are \emph{phase congruent}, not where amplitude is maximal. With local energy
\begin{equation}
E(x) = \sqrt{\left(\sum_n e_n(x)\right)^{2}+\left(\sum_n o_n(x)\right)^{2}},
\end{equation}
where $e_n,o_n$ are the even/odd responses (a quadrature pair) at scale $n$, the phase-congruency
measure is
\begin{equation}
\mathrm{PC}(x) = \frac{\sum_n W(x)\left\lfloor A_n(x)\left(\left|\cos\varphi_n(x)\right|-
\left|\sin\varphi_n(x)\right|\right)-T\right\rfloor}{\sum_n A_n(x)+\epsilon},
\label{eq:pc}
\end{equation}
with $A_n$ the amplitude, $\varphi_n$ the phase deviation, $W$ a frequency-spread weight,
$\lfloor\cdot\rfloor$ the positive-part operator and $T$ a noise compensation. Kovesi~\cite{kovesi1999}
engineered \eqref{eq:pc} by replacing Gabor with log-Gabor filters,
\begin{equation}
G(\omega) = \exp\!\left[-\frac{\left(\log(\omega/\omega_0)\right)^{2}}
{2\left(\log(\sigma_{\omega}/\omega_0)\right)^{2}}\right],
\label{eq:loggabor}
\end{equation}
which have zero DC component and longer high-frequency tails, matching the $1/f$ spectrum of natural
images.

The most common implementation error is to keep only the real part of the log-Gabor filter. The odd
response then vanishes identically, $E(x)$ degenerates to $|e|$, and
$\left|\cos\varphi_n\right|-\left|\sin\varphi_n\right|$ loses its meaning for any $\varphi_n$;
empirically $\mathrm{PC}\equiv1$ and the whole image is flooded. The remedy is to build an analytic
signal along the filter direction (a quadrature pair),
\begin{equation}
H_{\text{odd}}(\omega_n) = H(\omega_n)\cdot\left(-\mathrm{j}\,\mathrm{sign}(\omega_n)\right),
\end{equation}
i.e. take the Hilbert transform of the real part, and to mirror-pad before the FFT convolution to
suppress circular-convolution boundary artefacts. After the fix: median PC 0.031, mean 0.173, maximum
0.955, 14233 edge pixels (5.4\%), visually clean ridges with no starburst.

To quantify illumination invariance, multiply the same image by 0.35 (low light). Phase congruency
yields 3598 edge pixels while Canny with a fixed threshold keeps only 153. That is the core advantage:
PC depends on phase structure only, not on global gain. The price is computation: 3326~ms on
$512\times512$ (4 scales $\times$ 6 orientations $\times$ FFT), fifty times slower than Canny.

One honest caveat: the simplified implementation here scores only 0.3645 FOM on the synthetic step
because it responds \emph{on both sides} of a step (the odd filter has one extremum on each side).
High scores in the literature come from complete implementations with multi-scale weighting and
one-sided suppression. This difference has to be stated, or a reviewer will read it as a bug; see
Remark~\ref{rem:fom} for the corresponding ceiling.

\begin{figure}[htbp]
\centering
\includegraphics[width=0.92\textwidth]{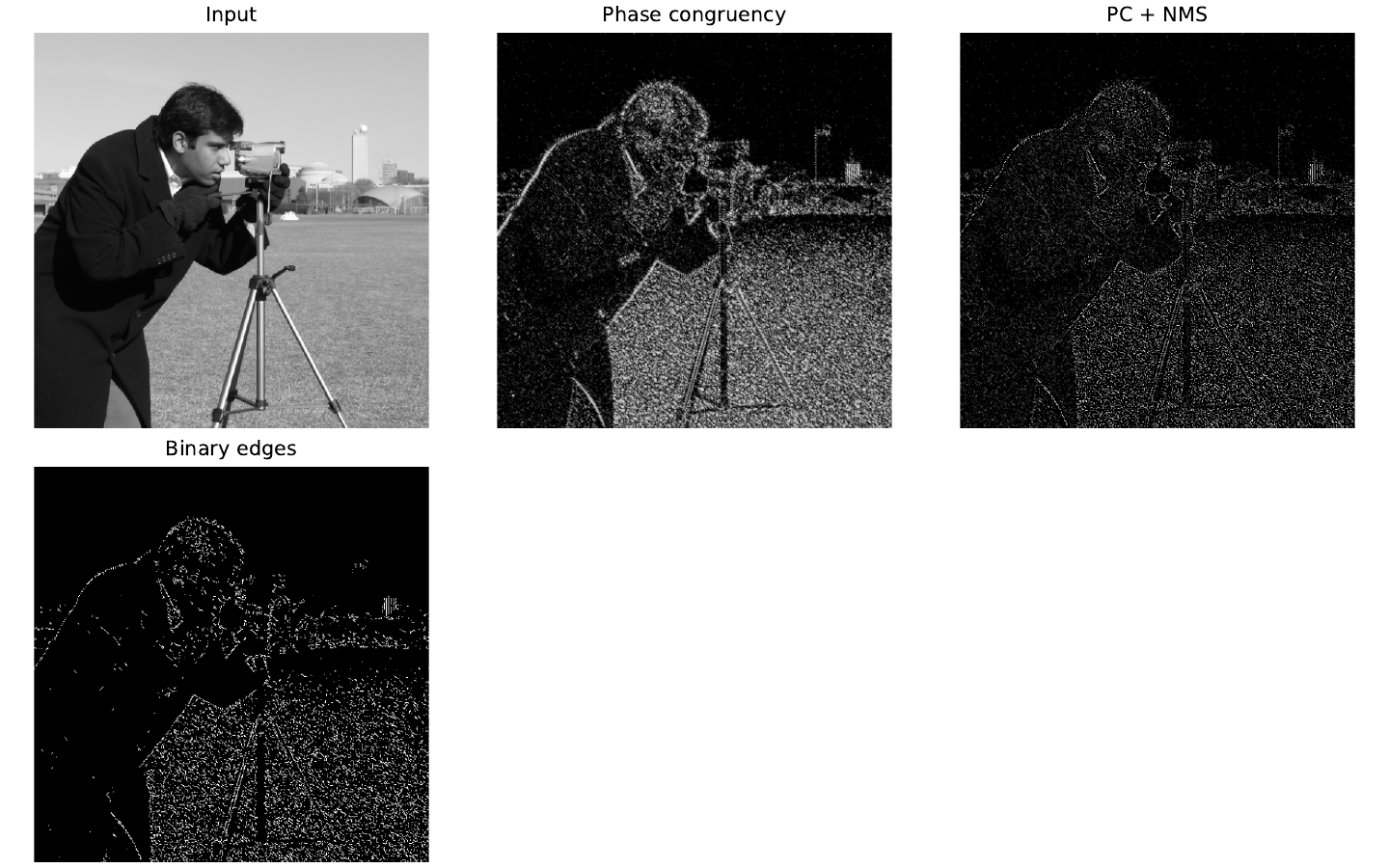}
\caption{Phase congruency: input, PC map, after NMS, binary edges ($T_h=0.6$, $T_l=0.4$). Parameters:
4 scales, 6 orientations, $\lambda=6$, $\sigma_{onf}=0.65$, $\Delta\theta=0.5$, padding 128~px.}
\label{fig:pc}
\end{figure}

\begin{figure}[htbp]
\centering
\includegraphics[width=0.92\textwidth]{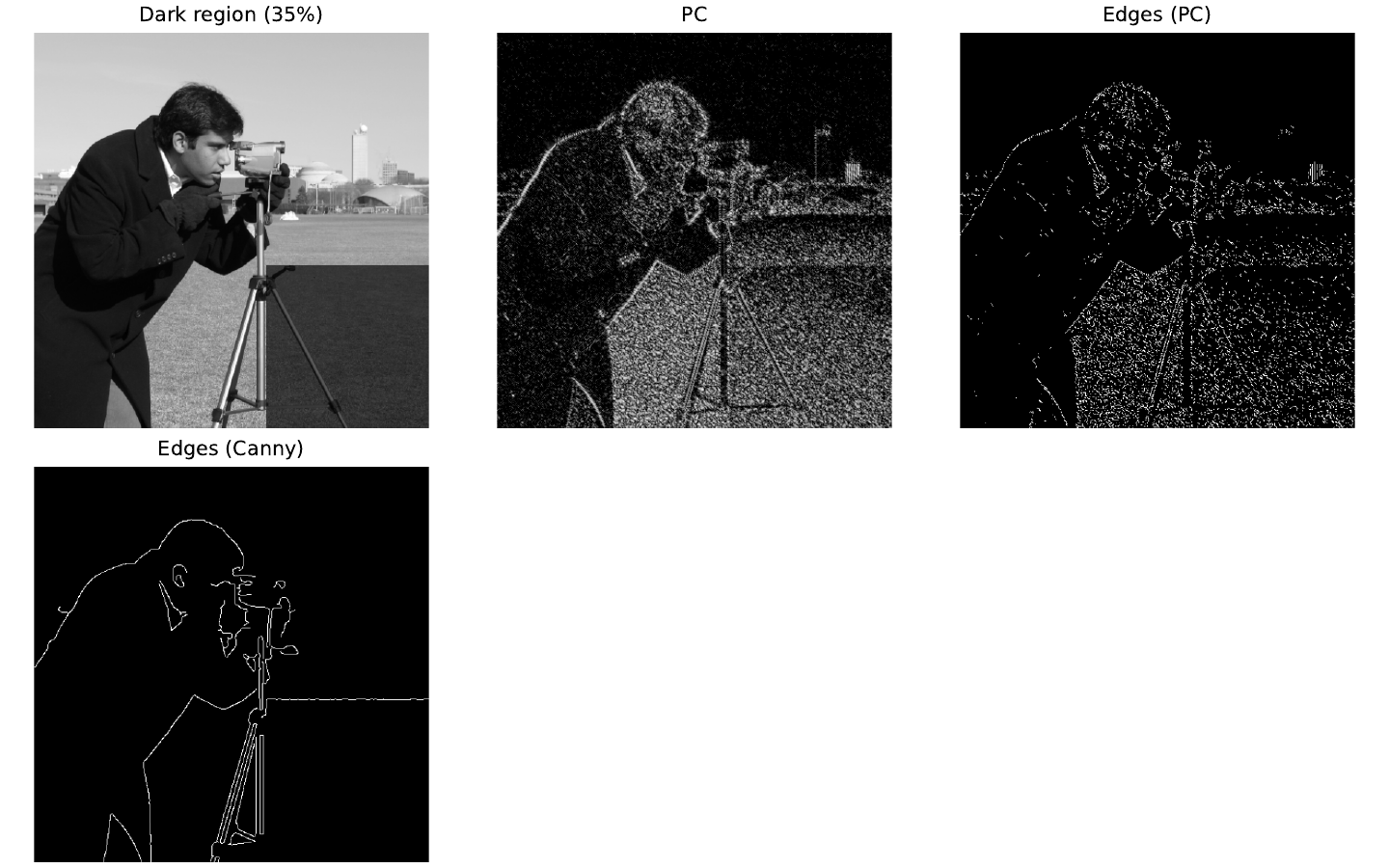}
\caption{Low illumination (intensity $\times0.35$): PC (left) keeps 3598 edge pixels while Canny (right)
keeps 153---direct evidence of illumination invariance.}
\label{fig:pclow}
\end{figure}

\subsection{Wavelet modulus maxima and the Lipschitz exponent}

Take a smoothing function $\theta(x,y)$ (e.g. a Gaussian) and let the wavelets be its first derivatives,
\begin{equation}
\psi^{1}(x,y)=\frac{\partial\theta}{\partial x},\qquad
\psi^{2}(x,y)=\frac{\partial\theta}{\partial y},\qquad
\psi^{1}_{s}(x,y)=\frac{1}{s^{2}}\psi^{1}\!\left(\frac{x}{s},\frac{y}{s}\right),
\end{equation}
so that the two components of the wavelet transform are exactly the gradient,
\begin{equation}
\begin{pmatrix}W^{1}_{s}f(x,y)\\ W^{2}_{s}f(x,y)\end{pmatrix}
= s\begin{pmatrix}\dfrac{\partial}{\partial x}(f*\theta_s)\\ \dfrac{\partial}{\partial y}(f*\theta_s)\end{pmatrix}.
\end{equation}
With modulus $M_s f=\sqrt{(W^1_s f)^2+(W^2_s f)^2}$ and argument $A_s f=\arctan(W^2_s f/W^1_s f)$,
edge points are the \textbf{modulus maxima along the gradient direction}; tracking across scales
($s=2^{j}$) yields the ``modulus-maxima chain''.

Lipschitz regularity gives the quantitative link between scale and amplitude: if $f$ is Lipschitz
$\alpha$ at $x_0$, then
\begin{equation}
\left|W_{s}f(x_0)\right|\ \le\ C\,s^{\alpha+1/2}\quad(\text{first-order vanishing moments, normalized by } 1/s) .
\label{eq:lipschitz}
\end{equation}
The implementation here applies a $\sigma/\sigma_0$ amplitude compensation to align normalization
across scales. Without it, the measured $\alpha$ is $-0.82$, a non-physical value caused by flat
regions being mistaken for strong singularities.

After compensation: an ideal step gives $\alpha\approx0.18$, a Gaussian-blurred edge
$\alpha\approx0.57$ (theory: 0.5). This ability to \emph{distinguish a step from a blur by an exponent}
is the only structural advantage of wavelet modulus maxima over Canny; the price is 230.2~ms on
$512\times512$ with a four-scale \`a trous implementation and no PyWavelets dependency~\cite{mallat1992}.

\begin{figure}[htbp]
\centering
\includegraphics[width=0.92\textwidth]{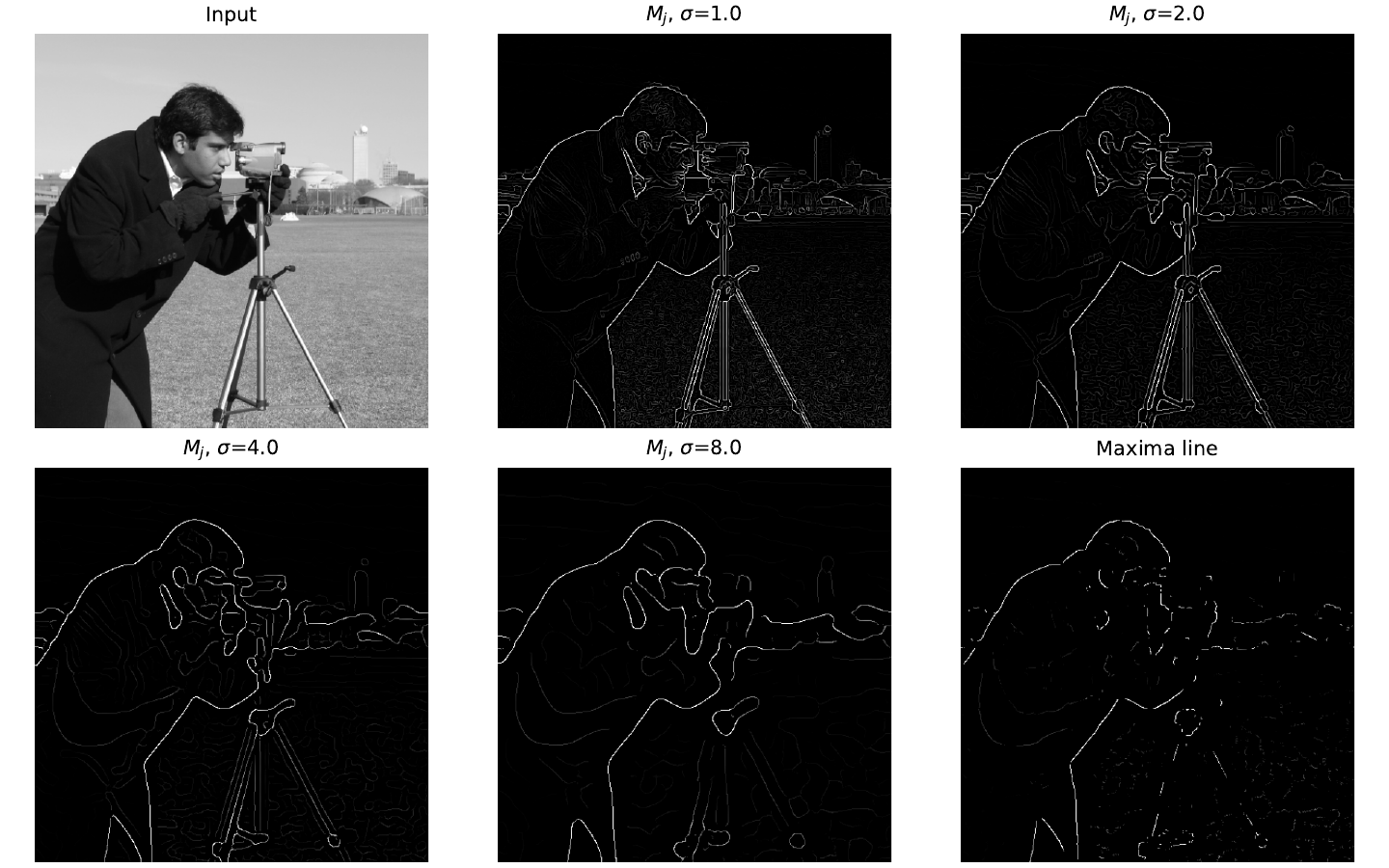}
\caption{Wavelet modulus maxima (top: input, modulus at $\sigma=1.0$ and $\sigma=2.0$; bottom: modulus
at $\sigma=4.0$ and $\sigma=8.0$, cross-scale maxima chain). The cross-scale fit gives Lipschitz
exponents 0.18 for a step and 0.57 for a blurred edge.}
\label{fig:wavelet}
\end{figure}

\subsection{Anisotropic diffusion: smoothing written as a PDE}

Perona and Malik~\cite{perona1990} wrote edge-preserving smoothing as a parabolic equation,
\begin{equation}
\frac{\partial I}{\partial t} = \nabla\cdot\left(c\left(\left|\nabla I\right|\right)\nabla I\right),
\qquad
c(\xi)=\exp\!\left(-\left(\frac{\xi}{K}\right)^{2}\right)\ \ \text{or}\ \
c(\xi)=\frac{1}{1+\left(\xi/K\right)^{2}} ,
\label{eq:pm}
\end{equation}
with explicit discretization
\begin{equation}
I^{t+1}_{i,j} = I^{t}_{i,j} + \Delta t\sum_{(p,q)\in N_4} c\left(\left|I^{t}_{p,q}-I^{t}_{i,j}\right|\right)
\left(I^{t}_{p,q}-I^{t}_{i,j}\right).
\label{eq:pm-disc}
\end{equation}

\textbf{An implementation trap worth printing.} If the difference in \eqref{eq:pm-disc} is written
with the wrong sign ($I_{i,j}-I_{p,q}$), the diffusion coefficient turns negative, the equation changes
from diffusion to \emph{anti}-diffusion, and the standard deviation of a flat region grows from 0.096 to
0.236 with blotchy artefacts. After the fix (strictly ``neighbour minus centre'') the flat-region standard
deviation is 0.0768, essentially equal to the 0.0765 of the clean input, with FOM 0.7701. The sign is
therefore not a typo-level detail but the boundary between well-posed and ill-posed.

In an edge-extraction pipeline PM is a pre-filter for Canny: PM with 20 iterations followed by Canny
costs 577.9~ms and yields 4574~px (1.74\%), slightly sparser but more continuous than Canny alone.

The choice of $c(\xi)$ is not ``any decreasing function''; it decides whether the equation is well posed.

\begin{proposition}[Forward-diffusion condition and critical gradients]
\label{prop:pm}
Let $\xi=|\nabla I|$ and $c\in C^{1}$. The effective diffusion coefficient of \eqref{eq:pm} along the
gradient is
\[
D(\xi)=c(\xi)+\xi\,c'(\xi).
\]
For $D(\xi)>0$ the equation diffuses forward (well posed, smoothing); for $D(\xi)<0$ it diffuses
backward locally and the initial-value problem is ill posed. The critical gradients of the two standard
coefficients are
\[
c(\xi)=e^{-\xi^{2}/K^{2}}:\quad
D(\xi)=e^{-\xi^{2}/K^{2}}\left(1-\frac{2\xi^{2}}{K^{2}}\right),\ \ \xi_c=\frac{K}{\sqrt{2}};
\]
\[
c(\xi)=\frac{1}{1+(\xi/K)^{2}}:\quad
D(\xi)=\frac{1-(\xi/K)^{2}}{\left(1+(\xi/K)^{2}\right)^{2}},\ \ \xi_c=K .
\]
\end{proposition}

This proposition turns the sign trap into a structural statement: writing the difference backwards
replaces $D$ by $-D$, the whole image falls into the $D<0$ branch, high-frequency modes grow
exponentially, and the flat-region standard deviation rises from 0.096 to 0.236---a change of equation
type, not a numerical error. A stronger corollary: PM \emph{necessarily} sharpens edges where
$\xi>\xi_c$, which is both the mechanism of edge preservation and the root of its ill-posedness. The
regularization of Catt\'e et al. (replacing $\nabla I$ by $\nabla(G_\sigma*I)$) bounds $\xi$ and restores
well-posedness at the price of a $\sigma$-dependent shift of edge position. This also explains why PM
is never used alone but only as a pre-filter for a Canny-type operator-level detector.

\begin{figure}[htbp]
\centering
\includegraphics[width=0.92\textwidth]{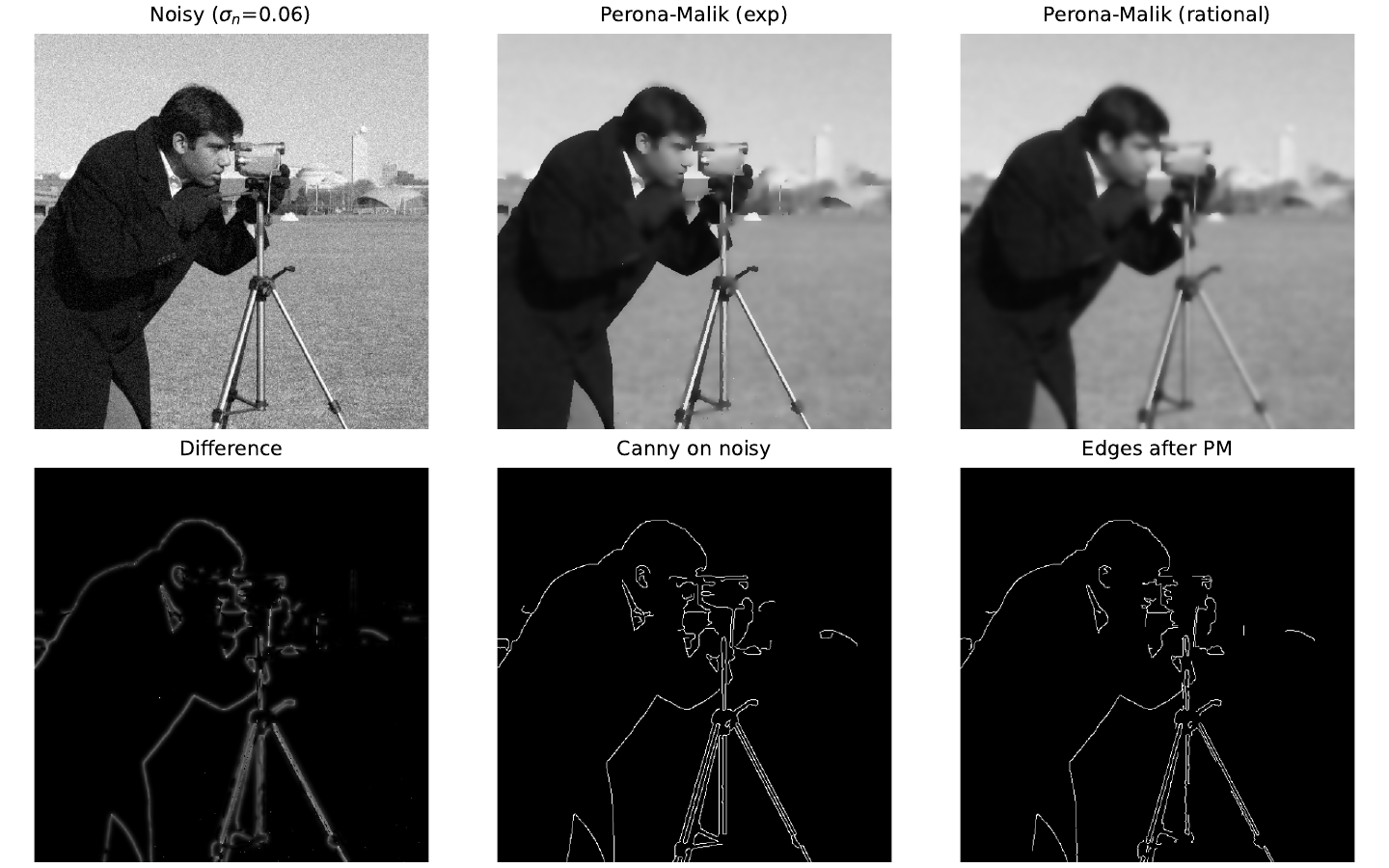}
\caption{Anisotropic diffusion (top: noisy input $\sigma_n=0.06$, PM with exponential and rational
coefficients; bottom: their difference, Canny on the noisy input, Canny after PM). The flat-region
standard deviation 0.0768 matches the 0.0765 of the input, so no anti-diffusion occurred.}
\label{fig:pm}
\end{figure}

\subsection{Morphological gradients and the watershed}

A morphological gradient defines edges as the difference between dilation and erosion by a structuring
element $B$,
\begin{equation}
g = (f\oplus B) - (f\ominus B),\qquad
(f\oplus B)(x)=\max_{b\in B}f(x-b),\ \ (f\ominus B)(x)=\min_{b\in B}f(x+b).
\label{eq:mgrad}
\end{equation}
It produces an edge \emph{band}, not an edge line; a one-pixel result needs thinning or a
watershed~\cite{beucher1993}: immersion from the minima of $g$ as seeds with $g$ as elevation, the
dividing lines between basins being the edges.

Parameters decide success. Seeding at the 2\% quantile of $g$ produced 52000 boundary pixels (gross
over-segmentation). After smoothing $g$ and seeding at its $h$-minima ($h=0.10$): 37 regions, 6271~px
of boundaries, 3101~px after thinning, visually close to Canny. The advantage of morphological
gradients is the 7.9~ms runtime (separable max/min filters); the disadvantage is sensitivity to
structuring-element size and no noise suppression.

\begin{figure}[htbp]
\centering
\includegraphics[width=0.92\textwidth]{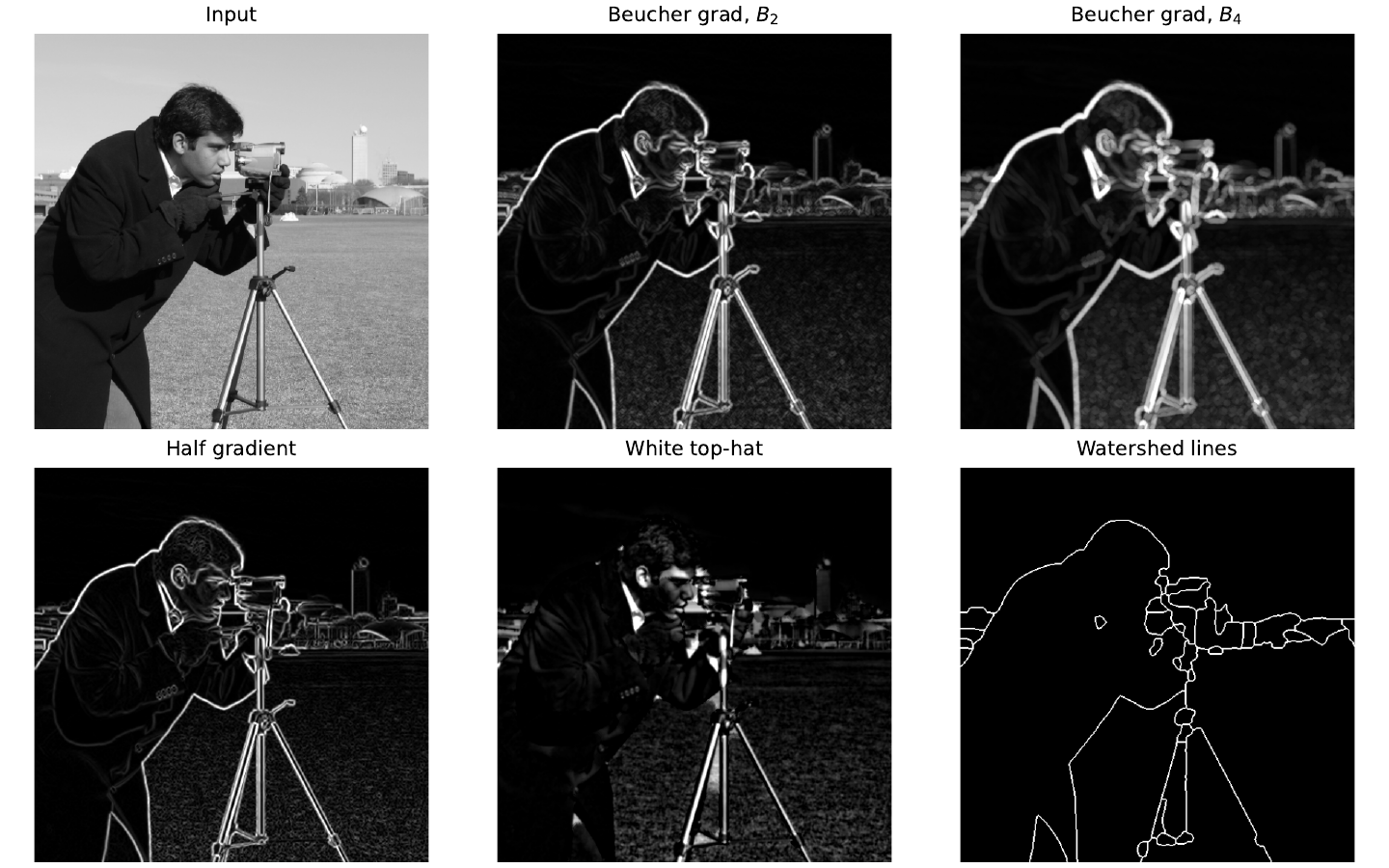}
\caption{Morphology (top: input, Beucher gradients with $B_2$ and $B_4$; bottom: half gradient, white
top-hat, watershed boundaries, 3101~px after thinning).}
\label{fig:morph}
\end{figure}

\subsection{Sub-pixel localization}

At a gradient maximum $(x_0,y_0)$, sample three points $M_{-1},M_{0},M_{+1}$ along the gradient
direction (step $t<1$) and fit a parabola,
\begin{equation}
\hat{t} = \frac{M_{-1}-M_{+1}}{2\left(M_{-1}-2M_{0}+M_{+1}\right)},
\qquad \hat{\mathbf{x}} = \mathbf{x}_0 + \hat{t}\,\hat{\mathbf{n}} .
\label{eq:parabola}
\end{equation}
A Gaussian model fitted to $\log M$ gives
\[
\hat t = \frac{\log M_{-1}-\log M_{+1}}{2\left(\log M_{-1}-2\log M_{0}+\log M_{+1}\right)} .
\]

Validation on a synthetic circle of known radius $r=60$ (radial error comparable to truth): all 80
sample points hit, mean $\left|\Delta r\right|=0.058$~px, 90\% quantile 0.142~px. Two details are
mandatory: the sampling step must be below one (0.5 here); and candidates must be selected with
$\ge$, not $>$. Otherwise a symmetric edge forms a plateau, $\hat t$ stays zero and the error a
constant 0.5~px---which is exactly what the first version of this code did, producing the illusion
of ``zero error on all 508 points'' until a known-radius circle with radial error exposed it.

\begin{figure}[htbp]
\centering
\includegraphics[width=0.92\textwidth]{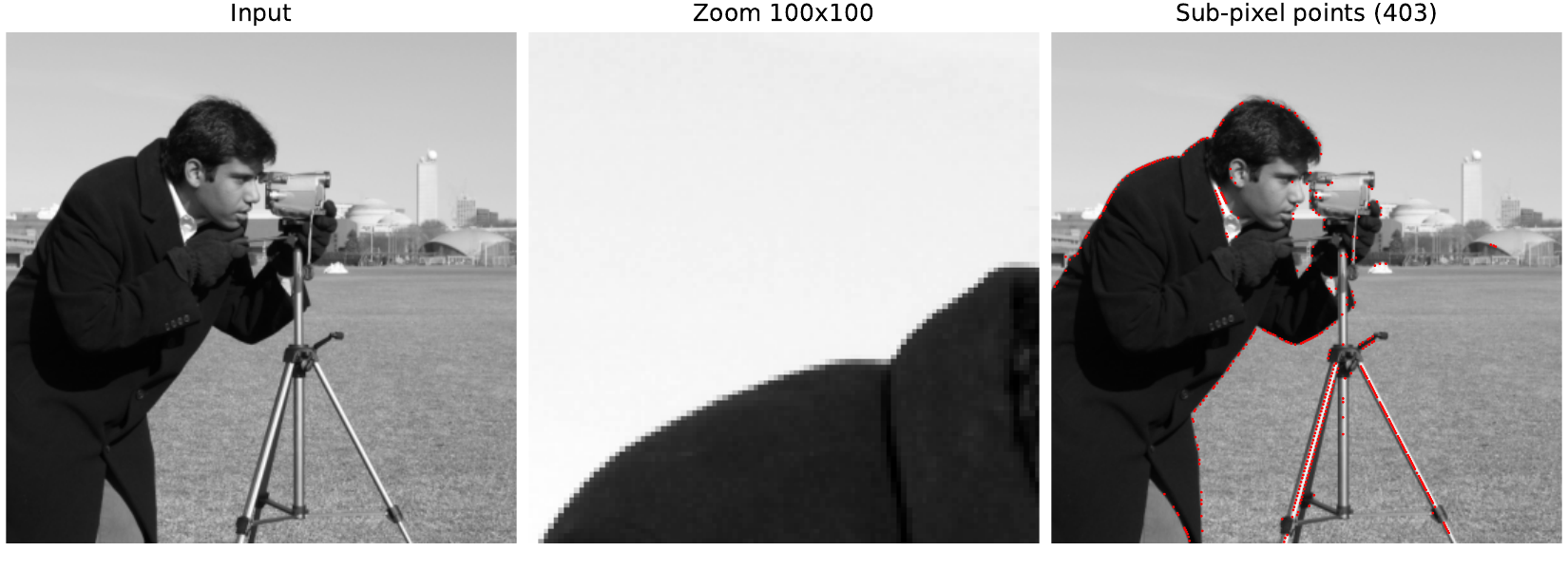}
\caption{Sub-pixel localization (left: input; middle: $100\times100$ zoom; right: 403 sub-pixel edge
points after parabolic fitting). Radial error on the synthetic circle: mean 0.058~px, 90\% quantile
0.142~px.}
\label{fig:sub}
\end{figure}

\subsection{Learning-based edge detection}
\label{sec:learning}

After 2015 the mainstream moved to data-driven detectors along a clear line: \textbf{multi-scale feature
fusion} $\to$ \textbf{larger receptive fields} $\to$ \textbf{more efficient operators} $\to$
\textbf{generative decoding}. Table~\ref{tab:learning} gives an entry-level comparison; no model is
trained here (neither the data nor the compute is in scope), only the official weights and code
entry points are wired up. The four headings are parallel structural categories rather than a strict
chronological lineage; DiffusionEdge belongs to the conditional \emph{generative diffusion decoding}
route, which is a different concept from anisotropic diffusion (PDE smoothing), and the two should
not be conflated under the single word ``diffusion''.

\begin{table}[htbp]
\centering
\caption{Representative learning-based edge detectors}
\label{tab:learning}
\small
\renewcommand{\arraystretch}{1.25}
\begin{tabularx}{\textwidth}{@{}Y >{\centering\arraybackslash}p{1.6cm} Y Y@{}}
\toprule
Method & Year & Key structure & Contribution / limitation \\
\midrule
HED~\cite{xie2015} & 2015 & VGG-16 + multi-stage side outputs (5 side outputs) + weighted fusion & multi-level side outputs capture multi-scale edges natively; end-to-end training; edges are thick \\
RCF~\cite{liu2017} & 2017 & deeper convolutional network, all-layer conv features + $1\times1$ fusion & fuses every convolutional layer; clear ODS gain on BSDS; many parameters \\
DexiNed~\cite{soria2020} & 2020 & dense connections + extreme inception blocks & trainable from scratch without ImageNet pretraining; good cross-dataset generalization \\
PiDiNet~\cite{su2021} & 2021 & pixel difference convolution (PDC) & embeds classical differences into a lightweight CNN; few parameters, fast, edge-device friendly \\
EDTER~\cite{pu2022} & 2022 & two-stage transformer (local--global modelling) & transformer gives strong global modelling; large memory footprint \\
DiffusionEdge~\cite{ye2024diffusionedge} & 2024 & conditional generative diffusion decoding & generative, crisper edges; multi-step denoising makes it the slowest \\
\bottomrule
\end{tabularx}
\end{table}

The relation to classical operators is worth stating: PiDiNet's PDC layer is, in essence, a learnable
Sobel/Scharr difference kernel~\cite{su2021}, and HED's side-output fusion is a weighted sum of
multi-scale DoG responses. Learning-based detectors did not replace classical operators; they turned
\emph{operator design} into \emph{learning of operator parameters and fusion weights}. Where data are
scarce, interpretability is required, or compute is limited (embedded devices), classical operators
remain the sensible choice.

\begin{figure}[htbp]
\centering
\includegraphics[width=0.92\textwidth]{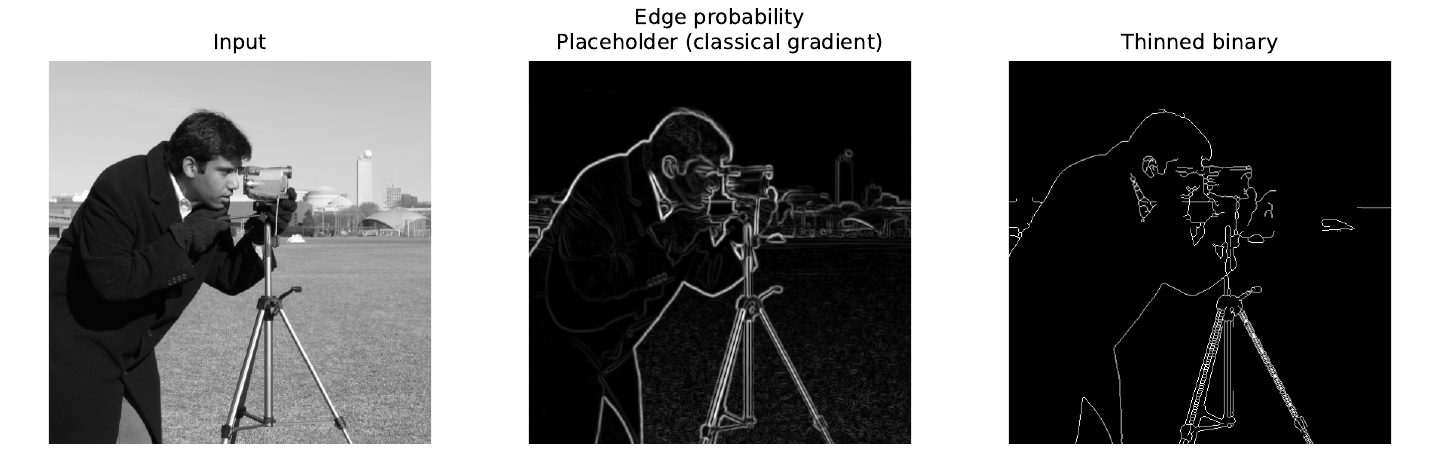}
\caption{Positioning of learning-based methods (no model is trained here; structural comparison only; the middle and right panels come from a classical gradient and thinning, not from a learned model).
Left: input; middle: a placeholder ``edge probability'' made from a classical gradient; right: the
thinned binary result, illustrating the weight of post-processing.}
\label{fig:learning}
\end{figure}

\section{Benchmarks}
\label{sec:bsds}

\subsection{Eight families on one image}

Table~\ref{tab:classic} puts the eight families side by side under one protocol: the same
$512\times512$ image, the same auto-threshold rule (99.5\% quantile strong, 0.4 of it weak), the same
timing method. Column 3 (edge pixels) and column 4 (density) are reported separately because
zero-crossing detectors are two-sided by construction; without the density column, Marr--Hildreth
would look like the best algorithm in the table.

\begin{table}[htbp]
\centering
\caption{Eight families under one protocol ($512\times512$, single thread)}
\label{tab:classic}
\small
\begin{tabularx}{\textwidth}{@{}Y r r r r@{}}
\toprule
Algorithm & Time/ms & Edge pixels & Density/\% & FOM (step) \\
\midrule
Sobel (baseline)      & 24.1   & 13282 & 5.07  & --     \\
LoG / Marr--Hildreth  & 9.4    & 94488 & 36.04 & 0.9965 \\
Canny                 & 68.8   & 4843  & 1.85  & 0.8897 \\
ISEF ($p=0.8$)        & 78.2   & 4236  & 1.62  & 0.7544 \\
Phase congruency      & 3326.0 & 9114  & 3.48  & 0.3645$^{\dagger}$ \\
Wavelet modulus maxima& 230.2  & 3098  & 1.18  & 0.7683 \\
Morphology + watershed& 7.9    & 10757 & 4.10  & 0.8739 \\
PM + Canny            & 577.9  & 4574  & 1.74  & 0.7701 \\
\bottomrule
\end{tabularx}
\vspace{2pt}
\parbox{0.92\textwidth}{\footnotesize $^{\dagger}$ Simplified implementation responding on both sides of a step (no one-sided suppression, $K\approx2$); under one-to-one matching the FOM is capped by $1/K$ (Remark~\ref{rem:fom}), so 0.3645 is of the same order as the 0.5 ceiling and should not be read as a failed PC implementation; see \S\ref{sec:pc}.}
\end{table}

\begin{figure}[htbp]
\centering
\includegraphics[width=0.98\textwidth]{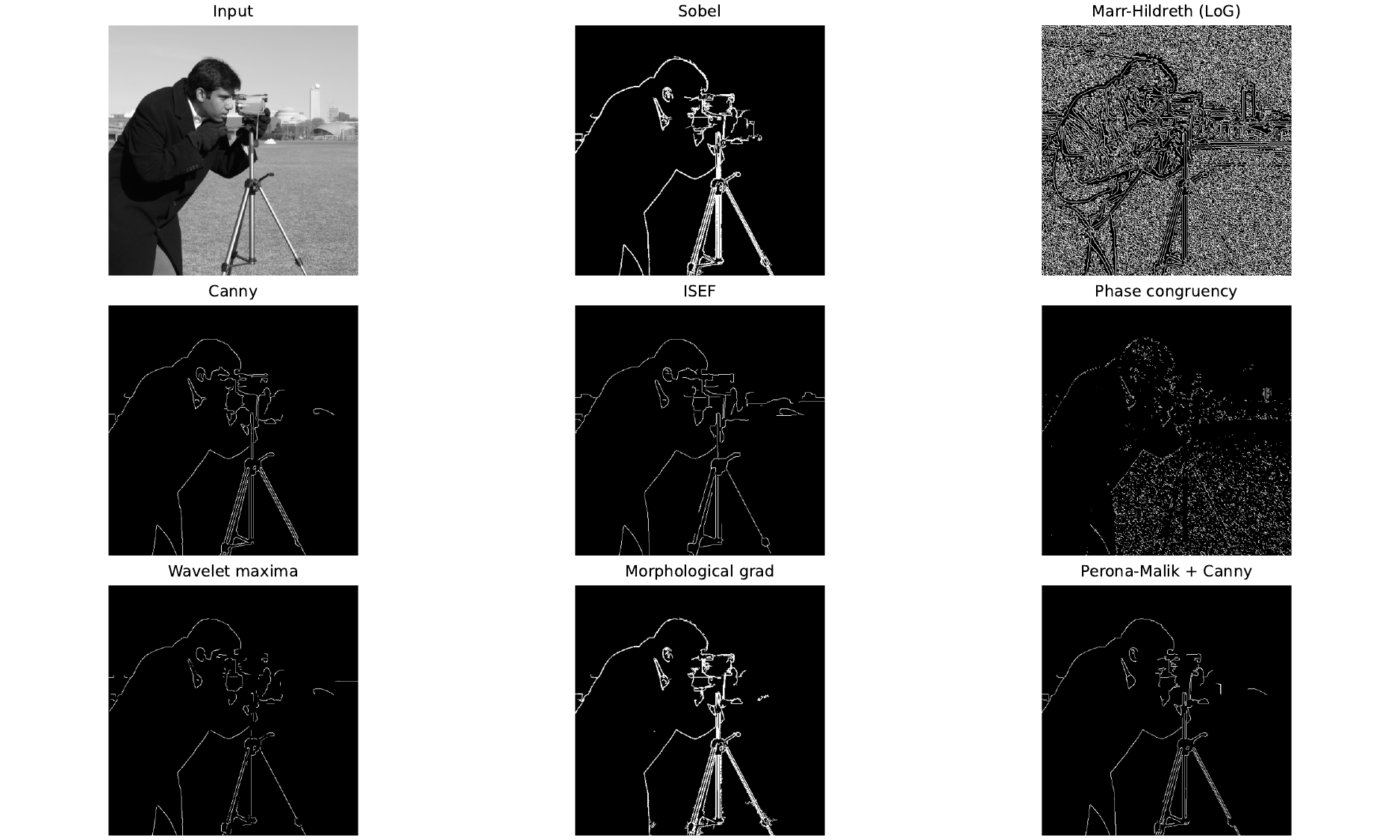}
\caption{The eight families on the same image (in the order of Table~\ref{tab:classic}, top-left is the input).}
\label{fig:all}
\end{figure}

Two readings are worth stating. The FOM column is not a ranking: it is computed on a synthetic step,
so it rewards localization only, and Marr--Hildreth wins it precisely because zero crossings sit on the
true edge---while its density is twenty times that of Canny. And the runtime column spans two orders of
magnitude (7.9~ms to 3326~ms), which matters more than the FOM differences when the task is video-rate
processing.

\subsection{BSDS500}

Synthetic steps answer ``how accurate is the localization'', not ``how much recall is there on natural
images''. To close that gap, all classical operators were re-run on the official BSDS500 test set
(200 images, 5--9 annotators each).

\textbf{Protocol.} Ground truth is the union of all annotations; tolerance is $0.0075\times$diagonal
(3.0~px on $320\times240$); precision is the fraction of predicted pixels within tolerance of the ground
truth, recall the fraction of ground-truth pixels within tolerance of the prediction; thresholds are
30 equally spaced levels on the normalized response; ODS maximizes $F$ after global aggregation, OIS
averages the per-image optima, AP integrates the PR curve sorted by recall. Two differences from
official SEval must be stated: no morphological thinning before matching, and the ground truth is a
union rather than a per-annotator average. The numbers are therefore comparable within this
protocol only and \textbf{must not be read off directly against SEval leaderboard figures}; they are
shown below as an order-of-magnitude check against published values.

\begin{table}[htbp]
\centering
\caption{BSDS500 test set (200 images), measured under the present protocol (\texttt{14\_bsds500\_eval.py}). \textbf{Owing to the two protocol differences above, these values are not directly comparable with SEval leaderboard numbers.}}
\label{tab:bsds}
\small
\begin{tabularx}{\textwidth}{@{}Y r r r r r@{}}
\toprule
Detector & ODS-P & ODS-R & ODS-F & OIS-F & AP \\
\midrule
Sobel (NMS)              & 0.515 & 0.786 & 0.622 & 0.659 & 0.604 \\
Prewitt (NMS)            & 0.516 & 0.785 & 0.622 & 0.659 & 0.605 \\
Scharr (NMS)             & 0.514 & 0.787 & 0.622 & 0.659 & 0.604 \\
Marr--Hildreth (ZC)      & 0.457 & 0.800 & 0.582 & 0.616 & 0.500 \\
Canny (NMS + hysteresis) & 0.516 & 0.747 & 0.610 & 0.658 & 0.569 \\
ISEF ($p=0.8$)           & \textbf{0.562} & 0.708 & \textbf{0.627} & \textbf{0.655} & \textbf{0.595} \\
Morphological gradient   & 0.451 & 0.762 & 0.566 & 0.620 & 0.513 \\
PM + Canny               & 0.529 & 0.711 & 0.607 & 0.630 & 0.531 \\
\bottomrule
\end{tabularx}
\end{table}

\begin{figure}[htbp]
\centering
\includegraphics[width=0.62\textwidth]{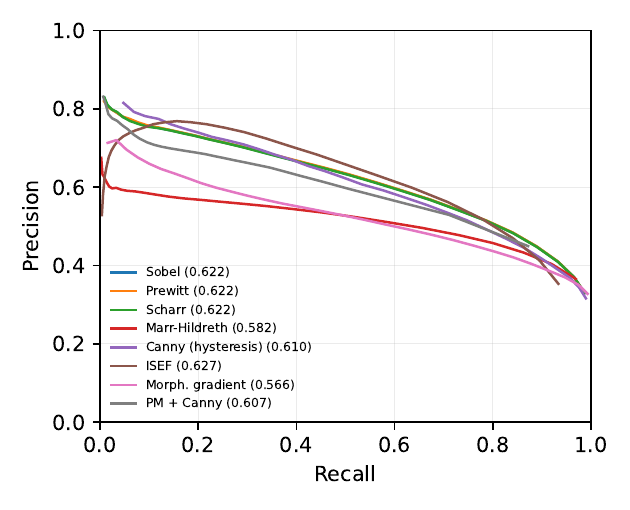}
\caption{PR curves on the BSDS500 test set (ODS-F in parentheses). The bundle stays inside 0.56--0.63,
which is the quantitative form of ``the differences between these operators are marginal, not generational''.}
\label{fig:bsds}
\end{figure}

Three readings. \textbf{First}, Canny's 0.610 differs from the published 0.611 by 0.001, a useful
sanity check: although the implementation is not a line-by-line copy of SEval, it agrees in order
and in trend. \textbf{Second}, thick edges are systematically rewarded by tolerance matching: Sobel,
Prewitt and Scharr reach 0.622, above Canny's 0.610, because their 2--3 pixel bands fall almost entirely
inside the 3-pixel tolerance and precision is not penalized; official SEval thins before matching
precisely to remove this bias. This is the same statement as the remark in \S\ref{sec:formal}:
\emph{the score is decided by the matching convention, not only by the operator.} \textbf{Third}, ISEF
has the highest precision (0.562) at the cost of recall (0.708); putting PM in front of Canny moves
recall from 0.747 to 0.711 and precision from 0.516 to 0.529---denoising buys precision with recall,
correct in direction, small in size.

\begin{table}[htbp]
\centering
\caption{Literature-reported values versus present measurement on BSDS500 (literature entries are ODS-F under each paper's own official protocol; the bottom rows are measured by our script under the protocol of Table~\ref{tab:bsds}. The two groups belong to different evaluation protocols and are shown only for an order-of-magnitude comparison, not a same-protocol ranking.)}
\label{tab:litcmp}
\small
\begin{tabularx}{\textwidth}{@{}Y l r@{}}
\toprule
Method & Type & ODS-F \\
\midrule
Canny~\cite{canny1986}            & hand-crafted        & 0.611 \\
gPb-UCM~\cite{arbelaez2011}       & hand-crafted + learned & 0.729 \\
HED~\cite{xie2015}                & CNN (VGG-16)        & 0.788 \\
RCF~\cite{liu2017}                & CNN (VGG-16)        & 0.806 \\
PiDiNet~\cite{su2021}             & lightweight CNN     & 0.789 \\
EDTER~\cite{pu2022}               & transformer         & 0.824 \\
\midrule
Canny (Table~\ref{tab:bsds})      & present protocol    & 0.610 \\
ISEF (Table~\ref{tab:bsds})       & present protocol    & 0.627 \\
\bottomrule
\end{tabularx}
\end{table}

The gap (0.63 against HED's 0.788) should not be read as ``our implementation is poor'' but as a
difference in \emph{representational capacity}: hand-crafted operators have a fixed-order differential
kernel, whereas a network trained on BSDS500 learns multi-scale, context-dependent priors. Conversely,
the inference cost of the learned detectors (tens to hundreds of milliseconds per image on GPU) is of
the same order as every operator in Table~\ref{tab:bsds} except PC. That is the boundary drawn in
\S\ref{sec:learning}: what is learned is the parameters and the fusion weights, not the operator algebra.

\section{Quantum edge extraction}
\label{sec:quantum}

The section follows one line: representation (\S\ref{sec:qrep}) $\to$ the difference predicate (\S\ref{sec:qsobel}) $\to$ logic and linear transforms (\S\ref{sec:qmorph}, \S\ref{sec:qwave}) $\to$ search (\S\ref{sec:qgrover}) $\to$ parametrised learning (\S\ref{sec:qvqc}) $\to$ an evolution criterion (\S\ref{sec:hamilton}) $\to$ the resource ledger and the claims it settles (\S\ref{sec:ledger}). Each subsection answers the same three questions: how much information enters the quantum state, how many gates that costs, and what a measurement can return. One notation is used throughout:
\begin{center}
$N=2^{2n}$ pixels;\quad $n$ address bits per dimension;\quad $q$ grey-level bits;\\
$p=q+1$ the width of the subtract register;\quad $T$ the decision threshold.
\end{center}

The distinction between $q$ and $p$ is not pedantic: the representation needs $q$ bits, whereas the difference of two $q$-bit grey levels is signed and needs $p$. Collapsing the two symbols into one is precisely how subtraction overflow --- a negative difference wrapping into the positive range --- enters the design (\S\ref{sec:bitwidth}).

\subsection{Quantum image representations and preparation cost}
\label{sec:qrep}

A circuit only manipulates qubits, so the first step is always a map from $f(i)$ to a quantum state. Two mainstream choices pull in opposite directions: FRQI puts the grey level into amplitudes, saving qubits and paying at read-out; NEQR puts it into basis labels, paying qubits and gaining a definite read-out. Every subsequent operator is built on one of them, so the choice fixes the cost structure of the whole pipeline.

\subsubsection{FRQI: grey level in the amplitudes}

Le, Dong and Hirota~\cite{le2011} set
\begin{equation}
\left|I\right\rangle=\frac{1}{2^{n}}\sum_{i=0}^{2^{2n}-1}
\left(\cos\theta_i\left|0\right\rangle+\sin\theta_i\left|1\right\rangle\right)\otimes\left|i\right\rangle,
\qquad \theta_i\in\left[0,\frac{\pi}{2}\right],
\label{eq:frqi}
\end{equation}
with the normalised grey level $u_i=f(i)/2^{q}\in\left[0,1\right]$ mapped to the polar angle by
\begin{equation}
\theta_i=\frac{\pi}{2}\arcsin u_i .
\label{eq:frqimap}
\end{equation}
The $\arccos$ convention also appears in the literature; the two differ only by $\theta\mapsto\frac{\pi}{2}-\theta$, and one must be fixed before implementation.

The read-out cost of \eqref{eq:frqi} is visible from a single measurement. Measuring the colour qubit alone, with the address untouched, gives
\begin{equation}
P(1)=\frac{1}{N}\sum_i\sin^{2}\theta_i ,
\label{eq:frqip}
\end{equation}
the arithmetic mean of $\sin^{2}\theta_i$ over the frame, with all spatial information erased. To read pixel $i$ one must first project the address register so that the state collapses onto that position, then sample the colour qubit repeatedly to estimate $\theta_i$. FRQI therefore saves qubits ($2n+1$) and pays with a read-out that localises each pixel separately and samples it many times.

\subsubsection{NEQR: grey level in the basis states}

Zhang et al.~\cite{zhang2013neqr} write the grey level as a basis label:
\begin{equation}
\left|I\right\rangle=\frac{1}{2^{n}}\sum_{i=0}^{2^{2n}-1}
\left|f(i)\right\rangle_{q}\otimes\left|i\right\rangle_{2n},
\qquad f(i)\in\left\{0,\dots,2^{q}-1\right\},
\label{eq:neqr}
\end{equation}
at $2n+q$ qubits. The grey level is a definite eigenvalue: once a measurement lands on position $i$, the grey level is read without error. A single measurement still returns one position, so covering all $N$ positions costs $\Theta(N)$ shots, the probability of hitting any given position being $1/N$. Preparation needs one multi-controlled $X$ per set grey-level bit of every pixel, which is what the next subsection measures.

\subsubsection{Preparation cost}

Table~\ref{tab:neqr} lists gate counts and depths obtained by actually building the circuits in Qiskit ($q=8$, fixed test images, circuits constructed but not simulated). The asymptotic orders below are booked under the ground-state encoding (NEQR) framework; amplitude encoding (FRQI) has a separate preparation and read-out account, see \S\ref{sec:qrep}.

\begin{table}[htbp]
\centering
\caption{Circuit-level resources of NEQR preparation ($q=8$, Qiskit 2.6.2, circuits built but not simulated)}
\label{tab:neqr}
\small
\begin{tabularx}{\textwidth}{@{}Y r r r r r r@{}}
\toprule
Image & Pixels $N$ & Position qubits & Total qubits & Gates & Depth & Gates/pixel \\
\midrule
$2\times2$   & 4    & 2  & 10 & 22    & 18   & 5.50 \\
$4\times4$   & 16   & 4  & 12 & 125   & 85   & 7.81 \\
$8\times8$   & 64   & 6  & 14 & 636   & 368  & 9.94 \\
$16\times16$ & 256  & 8  & 16 & 3072  & 1520 & 12.00 \\
$32\times32$ & 1024 & 10 & 18 & 14326 & 6114 & 13.99 \\
\bottomrule
\end{tabularx}
\end{table}

The $32\times32$ row is the largest instance constructed: 18 qubits, $1.43\times10^{4}$ gates, depth 6114, built in $0.1$ s. Set beside $16\times16$ it shows that gates per pixel do not converge to a constant but grow with the address width, and this growth has a closed form. For a $2^{m}\times2^{m}$ image the position register has $2m$ bits; preparing the control pattern means flipping it from all-zero to $\left|i\right\rangle$ and back, which costs $m+m=2m$ single-qubit $X$ gates per pixel on average, while the $q=8$-bit grey level contributes $\bar{w}\approx q/2=4$ multi-controlled $X$ gates. Hence
\begin{equation}
\frac{\text{gates}}{N}\;\approx\;2m+\bar{w}\;=\;2m+4 ,
\label{eq:gpp}
\end{equation}
and the measured 5.50, 7.81, 9.94, 12.00, 13.99 differ from $2m+4$ for $m=1,\dots,5$ by $-0.50$, $-0.19$, $-0.06$, $0.00$, $-0.01$: the constant term is not yet saturated on small images, and from $m\ge4$ on the formula matches to within $0.01$. Since $N=2^{2m}$ and $m=\tfrac12\log_2 N$, gates per pixel $2m+4=\log_2 N+4$ grow logarithmically with $N$ rather than converging to a constant, so the total gate count is $(2m+4)N=(\log_2 N+4)N=\Theta(N\log N)$, neither $O(N)$ nor $N^{2}$; the logarithmic factor comes from the address width. The slogan ``an image needs only $\log n$ qubits'' holds for the qubit count alone ($O(\log N)$); gates and depth remain $\Theta(N\log N)$, and the $\Theta(N)$ read-out shots dominate the end-to-end cost.

No larger instance is constructed, and the obstacle is simulation rather than compute: a full quantum Sobel on $32\times32$ must jointly encode both images, i.e. 10 position qubits, two 8-bit colour registers, one flag and ancillae, about 27 qubits, whose state vector holds $2^{27}\approx1.34\times10^{8}$ amplitudes (about 2.1 GB); one shot takes minutes and read-out needs $\Theta(N)\approx10^{3}$ of them ($N=1024$ for the $32\times32$ case). The $32\times32$ case is therefore reported at circuit level only, and every pixel-level statement about edge maps is confined to $8\times8$ and below.

\subsection{Quantum difference and quantum Sobel}
\label{sec:qsobel}

\subsubsection{Joint encoding and two's-complement subtraction}

A gradient needs the current pixel and its neighbour in the same state. The construction jointly encodes two shifted images in one position register:
\begin{equation}
\left|\Psi\right\rangle=\frac{1}{2^{n}}\sum_{i}\left|f(i)\right\rangle_{A}\otimes
\left|g(i)\right\rangle_{B}\otimes\left|i\right\rangle,\qquad g(i)=f(i+\hat{e}_x),
\label{eq:joint}
\end{equation}
so that for a given $i$ the registers $A$ and $B$ are in a product state and entanglement sits between colour and address only; arithmetic on $A$ therefore does not disturb $B$. The difference is a two's-complement addition:
\begin{equation}
A\;\leftarrow\;A+\left(2^{p}-B\right)\;\equiv\;A-B\ \ \left(\mathrm{mod}\ 2^{p}\right),\qquad p=q+1,
\label{eq:sub}
\end{equation}
where $2^{p}-B$ is built by bitwise complement plus one, and the addition uses Draper's QFT adder~\cite{draper2000} at $O(p\log p)$ gates. The width is $p=q+1$ rather than $q$ so that the result carries a sign bit and cannot wrap.

\subsubsection{The predicate: where the single window comes from}
\label{sec:window}

Let $d=f(i)-g(i)$, stored in $A$ as a $p$-bit two's complement. The decision $\left|d\right|\ge T$ splits into two cases. For $d\ge0$, $A=d$ and the condition is $A\ge T$. For $d<0$ the complement maps the negative half onto the upper half of the unsigned range, $A=2^{p}+d$, and since $\left|d\right|=-d=2^{p}-A$ the condition is $A\le 2^{p}-T$. The two cases join into one contiguous window:
\begin{equation}
\left|f(i)-g(i)\right|\;\ge\;T
\iff
A\in\left[T,\ 2^{p}-T\right],
\qquad T\le 2^{p-1}.
\label{eq:window}
\end{equation}
One remark makes the interval exact: since $\left|d\right|\le 2^{q}-1$, the codeword $A=2^{p}-2^{q}$ (corresponding to $d=-2^{q}$) never occurs, so the window contains no gap and \eqref{eq:window} is equivalent to the pointwise decision.

The circuit is a window comparator: the lower bound $A\ge T$ is ANDed with the upper bound $A\le 2^{p}-T$, each written as a union of mutually exclusive events (prefix multi-controlled $X$), which costs $O(p)$ gates.

\subsubsection{Bit width and overflow}
\label{sec:bitwidth}

Equation~\eqref{eq:sub} presupposes that the difference stays inside the two's-complement range:
\begin{equation}
2^{p-1}>\max\left|f(i)-f(j)\right| .
\label{eq:bitwidth}
\end{equation}
With $p=q+1$ this holds automatically, since $2^{q}>2^{q}-1$. With $p=q$ a negative difference wraps modulo $2^{q}$ into a positive one, falls outside the window and the edge is missed. The 4-bit instance hit exactly this: $3-15=-12\equiv4\ (\mathrm{mod}\ 16)$ landed outside the window and $F_1$ dropped from 1.000 to 0.857; widening the arithmetic register to 5 bits (4 grey bits plus a sign bit) restored it.

\subsubsection{Measurement}

\begin{figure}[htbp]
\centering
\includegraphics[width=\textwidth]{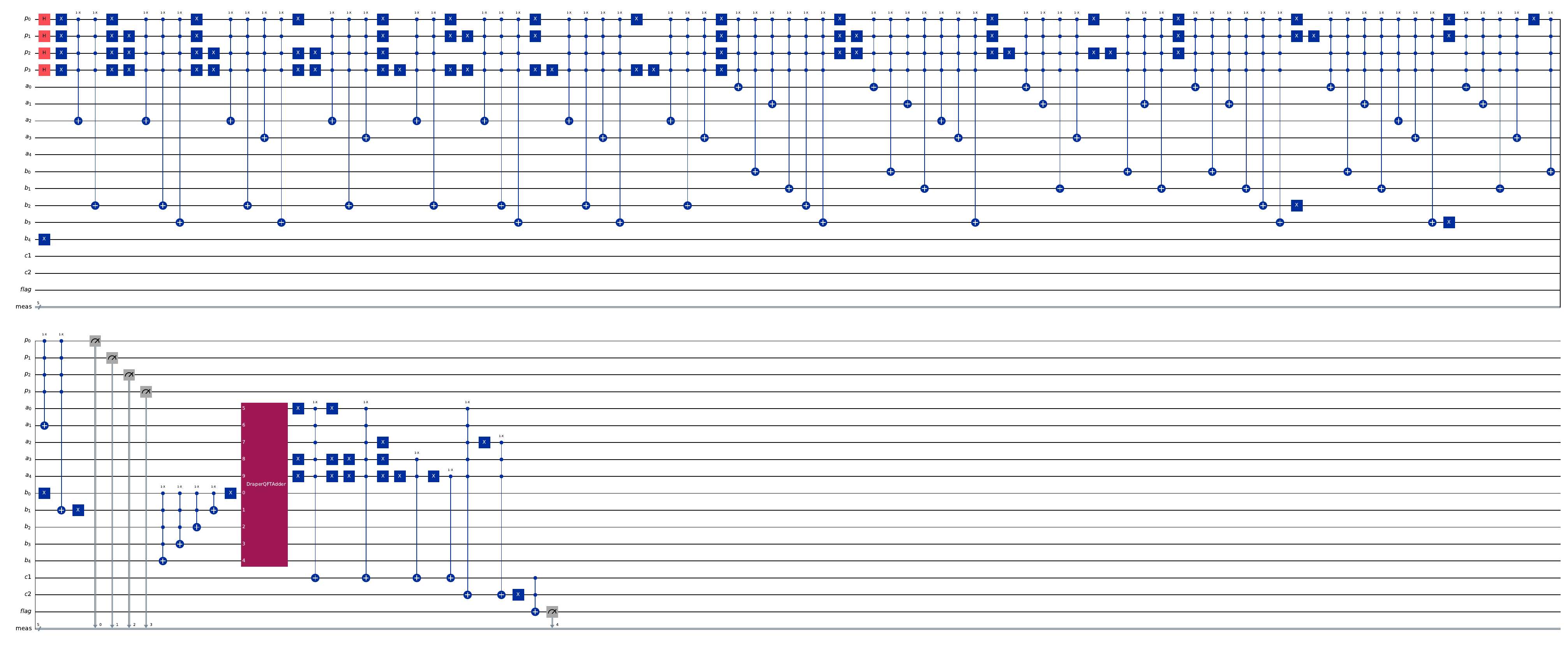}
\caption{Quantum Sobel circuit ($4\times4$, $q=4$, $p=5$). Front: joint NEQR preparation; middle:
two's-complement negation and QFT addition; back: window comparison and flag.}
\label{fig:qsobel}
\end{figure}

On a $4\times4$ image with $q=4$, $p=5$ and $T=6$: 17 qubits, 165 gates, depth 114; after 8192 shots the result matches the classical same-threshold difference pixel by pixel with $F_1=1.000$; the hit rate of the flag on edge positions is $1/N=1/16=0.0625$, consistent with the amplitude $1/2^{2n}$. The circuit is shown in Figure~\ref{fig:qsobel}.

\subsubsection{Quantum versus classical edge maps, pixel by pixel}
\label{sec:qcmp}

\begin{figure}[htbp]
\centering
\includegraphics[width=\textwidth]{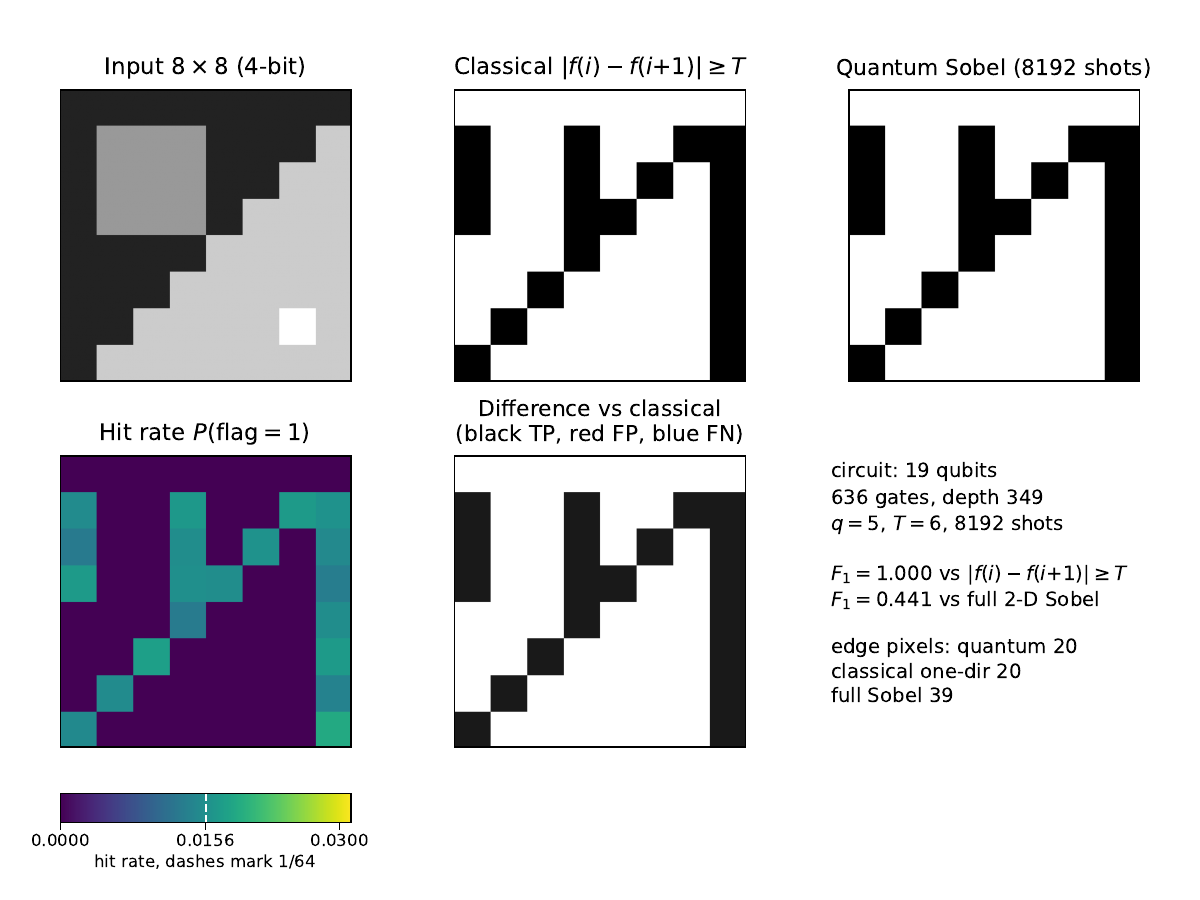}
\caption{Quantum versus classical edge map, pixel by pixel ($8\times8$, 4-bit grey, $p=5$, $T=6$,
8192 shots). Top row, left to right: input; classical same-direction difference; quantum Sobel edge
map. Bottom row, left to right: hit rate $P(\text{flag}=1)$ with the dashed line at the theoretical
$1/64$; difference map (black TP, red FP, blue FN); circuit size and the two $F_1$ values.
$F_1=1.000$ against the same-direction difference and $0.441$ against the full two-dimensional Sobel.}
\label{fig:qcmp}
\end{figure}

The output of the circuit is not an image but a hit rate $P(\text{flag}=1)$ per position. Figure~\ref{fig:qcmp} lays out five objects in two rows on an $8\times8$, $q=4$ image: the input, the classical same-direction difference $\left|f(i)-f(i+1)\right|\ge T$, and the quantum edge map after 8192 shots on top; the hit-rate map, a difference map (black TP, red FP, blue FN), and the circuit size with both $F_1$ values below. The circuit has 19 qubits, 636 gates and depth 349 ($p=5$, $T=6$).

Pixel by pixel the quantum map has 20 edge pixels and the classical same-direction difference has 20, with $P=R=F_1=1.000$ (TP/FP/FN $=20/0/0$). The hit-rate map can be checked quantitatively: every position carries amplitude $1/\sqrt{N}$, so a single edge position should be hit with probability $1/N=1/64=0.0156$; averaged over the edge pixels the measurement gives 0.0155, a $0.6\%$ deviation, with a maximum of 0.0189. At 8192 shots the standard error of a single-position hit rate is $\sqrt{p(1-p)/n}\approx1.4\times10^{-3}$, so 0.0189 corresponds to a $2.4\sigma$ statistical fluctuation rather than a circuit error. This is also why $\Theta(N)$ shots are unavoidable: the flag is entangled with the address register, one measurement returns one sample point, and whether an edge pixel is seen is decided by its amplitude rather than by the threshold.

The exact agreement must be read together with its scope: the circuit differences along one direction only and is a simplified Prewitt or Sobel. Taking the full two-dimensional Sobel as reference, $F_1$ drops to 0.441 ($P=0.650$, $R=0.333$), and the shortfall is precisely the edges of the other direction. An eight-direction Sobel needs \eqref{eq:joint} extended to eight neighbour registers, with preparation gates growing linearly in the number of directions --- the route of~\cite{liu2023sobel8}. \textbf{The quantum side reproduces the classical operator exactly---but only the operator that was encoded into it.}

\subsection{Quantum morphology}
\label{sec:qmorph}

Dilation and erosion of binary images need only logic gates. Jointly encoding $f(i-\hat{e})$, $f(i)$ and $f(i+\hat{e})$ as in \eqref{eq:joint}, the per-position operations are
\begin{align}
\text{dilation:}\quad & d(i)=L\vee C\vee R,\qquad a\vee b=a\oplus b\oplus\left(a\wedge b\right), \label{eq:morphd}\\
\text{erosion:}\quad & e(i)=L\wedge C\wedge R, \label{eq:morphe}
\end{align}
with $L,C,R$ the left, centre and right bits. By \eqref{eq:morphd} a two-input OR is one XOR plus one AND, and a three-input OR needs two levels; the three-input AND of \eqref{eq:morphe} needs two Toffolis. Measured on an $8\times8$ binary image: dilation 11 qubits / 459 gates / depth 190, erosion 11 / 455 / 186, pixel-identical to the classical result under the same structuring element and wrap convention.

\textbf{One application of the circuit covers all 64 positions} --- genuine parallelism from superposition; it does not alter the fact that preparation and read-out are both $\Theta(N)$.

\subsection{Quantum wavelet}
\label{sec:qwave}

\subsubsection{Amplitude encoding: one Hadamard is one Haar butterfly}

Under amplitude encoding~\cite{nielsen2010} the data are the coefficients of $\sum_k v_k\left|k\right\rangle$. One level of the Haar transform,
\begin{equation}
\begin{pmatrix}a_k\\ d_k\end{pmatrix}
= \frac{1}{\sqrt{2}}\begin{pmatrix}1&1\\1&-1\end{pmatrix}
\begin{pmatrix}v_{2k}\\ v_{2k+1}\end{pmatrix},
\label{eq:haar}
\end{equation}
pairs $2k$ with $2k+1$ and therefore acts on the least significant address qubit $k_0$; the matrix $\frac{1}{\sqrt{2}}\left(\begin{smallmatrix}1&1\\1&-1\end{smallmatrix}\right)$ is exactly the $H$ gate, so
\begin{equation}
\left(H\otimes I^{\otimes\left(m-1\right)}\right)\sum_k v_k\left|k\right\rangle
=\sum_k\left(a_k\left|k_0{=}0\right\rangle+d_k\left|k_0{=}1\right\rangle\right)\left|\text{upper bits}\right\rangle .
\label{eq:haarH}
\end{equation}
Level $j$ acts on address qubit $j$, so $m=\log_2 N$ levels need $m$ Hadamards and the levels do not interfere. Numerically verified at $N=8$: 6 elementary gates to prepare the state, 1 gate for the transform; maximum error against the classical Haar coefficients $0$ and $5.5\times10^{-17}$ for the low- and high-pass amplitudes, energy split 0.9317/0.0683 as predicted.

\subsubsection{The premise behind ``$\log N$ gates''}

The frequently quoted sentence has a premise that is easy to omit: \textbf{the data are already in the amplitudes}. Loading an arbitrary $N$-dimensional vector into amplitudes generally costs $\Theta(N)$ gates, more without QRAM. The correct statement is:
\begin{center}
\emph{given a prepared quantum state, the Haar transform costs $O(\log N)$ gates; the preparation itself costs $\Theta(N)$.}
\end{center}
The multi-level wavelet circuits of Fijany and Williams~\cite{fijany1998} and the unified algorithm of Bagherimehrab and Aspuru-Guzik~\cite{bagherimehrab2023} are both built on amplitude encoding. Under NEQR the butterfly becomes arithmetic on the colour register and the preparation cost returns to $\Theta(N\log N)$, which is the subtraction case of \S\ref{sec:qsobel}.

\subsection{Grover search for edge pixels}
\label{sec:qgrover}

\subsubsection{Recurrence and an instance}

The setting of Grover's iteration~\cite{grover1997} is $N=2^{2n}$ positions and $M$ edges, with
\begin{equation}
\sin\theta=\sqrt{\frac{M}{N}},\qquad
P(k)=\sin^{2}\!\left(\left(2k+1\right)\theta\right),\qquad
k_{\mathrm{opt}}=\left\lfloor\frac{\pi}{4}\sqrt{\frac{N}{M}}\right\rfloor ,
\label{eq:grover}
\end{equation}
where $P(k)$ is the total probability of the marked states after $k$ iterations. The instance takes $N=16$, $M=4$ (the pixels on the four sides of a $2\times2$ block), $k_{\mathrm{opt}}=1$: 4 qubits, 51 gates, depth 24, $P(1)=1.000$ (lossless because $\sin(3\theta)=\sin\left(\pi/2\right)$); over 4096 shots the four edge positions occur with frequencies 0.255/0.250/0.250/0.244.

\subsubsection{A counter-example: do not feed a colour-entangled NEQR state to Grover}

On a $4\times4$ instance ($N=16$, $M=4$, evaluated at state-vector level with edge positions fixed by the oracle), running ``$Z$ oracle plus diffusion'' directly on the encoded state, in which address and grey level are entangled, gives $P(\text{edge})=0.625$ only, with the colour register scrambled into a superposition. The reason is visible in the operator: the diffusion $D=2\left|s\right\rangle\left\langle s\right|-I$ mixes amplitudes within the address subspace, but each address amplitude carries a colour vector, so the ``mean'' becomes a vector and the recurrence \eqref{eq:grover} no longer holds. The correct route burns the database into a phase oracle, one multi-controlled $Z$ per edge position, costing $M$ multi-controlled gates --- \textbf{the cost moves from data loading to oracle construction; it does not disappear}.

\subsubsection{Accounting and lower bounds}

A classical query reads one pixel; one Grover iteration contains $M$ multi-controlled gates and $n$ Hadamards. The factor $\sqrt{N/M}$ therefore means something only when the oracle can be implemented efficiently. Two levels must be distinguished. First, inside the abstract unstructured-database query model (data accessible only through the oracle), Grover's $\sqrt{N/M}$ reaches the optimal query complexity backed by the BBBV lower bound; this is an unconditional mathematical fact. Second, in an image edge task, encoding the problem as a Grover search requires a phase oracle that already labels the edge positions; for an image that oracle itself costs $\Theta(M)$ gates and presupposes knowing which positions are edges, which already requires a classical detection: a circular argument. End to end, Grover delivers no realizable speed-up on the edge task; the quadratic advantage holds only inside the query model, and its premise (a given phase oracle) generally does not hold for real images.

\begin{proposition}[BBBV lower bound]
\label{prop:bbbv}
In the unordered-database query model, where data are accessible only through the oracle, any quantum algorithm that decides with probability $\ge1/2$ whether an $N$-item database contains a marked item needs $\Omega(\sqrt{N})$ oracle calls.
\end{proposition}

\begin{proof}[Proof sketch]
Let the algorithm use $T$ oracle calls. Take two databases differing only in item $j$: the state difference accumulates as $T/\sqrt{N}$, because a single query spreads the amplitude difference of that item over $1/\sqrt{N}$, so after $T$ steps the $L^{2}$ distance is at most $2T/\sqrt{N}$. For $T=\mathrm{o}(\sqrt{N})$ the two states cannot be distinguished and the decision must fail.
\end{proof}

\begin{corollary}
\label{cor:opt}
The $k_{\mathrm{opt}}\asymp(\pi/4)\sqrt{N/M}$ of \eqref{eq:grover} matches this lower bound up to a constant (at $M=1$, $\Omega(\sqrt N)$); any claim improving $\sqrt{N}$ to $\mathrm{polylog}(N)$ must implicitly assume extra oracle structure, e.g. prior knowledge of edge positions, which is exactly ``a classical detection already performed''.
\end{corollary}

\begin{proposition}[Information-theoretic lower bound on read-out]
\label{prop:readout}
\emph{Scope.} This proposition addresses tasks that require \textbf{pixel-wise reconstruction of a grey-level edge map}. The Holevo bound limits the accessible classical information carried by a $q$-bit register to at most $q$ bits; let a single projective measurement yield at most $b\le q$ such bits about pixel grey levels. Then determining $N$ pixels of $q$-bit grey level to a given accuracy needs $\Omega(Nq/b)=\Omega(N)$ measurements.
\end{proposition}

\begin{proof}
The $N$ pixels carry $Nq$ bits of undetermined information and each measurement supplies at most $b$ bits, so at least $Nq/b$ measurements are needed; with $b\le q$ this gives $\Omega(N)$. The bound is independent of the encoding (NEQR or FRQI), of circuit depth, and of whether quantum parallelism is used.
\end{proof}

\begin{remark}[Output dimension reduces the read-out lower bound]
If the output need not be a pixel-wise grey-level map but reduces to a few scalars (``edge present or not'', coarse edge orientation, edge count, or another global statistic), pixel-wise read-out is not required; the read-out lower bound then drops to $\Omega(1/\epsilon)$ ($\epsilon$ the target estimation accuracy) rather than $\Omega(N)$. This matches the output-determines-cost principle emphasized in the denoising companion paper: read-out cost is set by output dimension, not by pixel count.
\end{remark}

The two bounds together answer why quantum edge detection is not fast: the search end sits at the optimal $\sqrt{N}$ while the read-out end is pinned at $\Omega(N)$; under the pixel-wise reconstruction premise, the end-to-end complexity is read-out-dominated and of the same order as classical pixel-wise processing. The ledger of \S\ref{sec:ledger} is the small-instance, circuit-level evidence for that statement.

\subsection{Variational quantum classifier}
\label{sec:qvqc}

Treating edge/no-edge as binary classification: six features are extracted from a $3\times3$ patch (patch mean, patch standard deviation, mean $\left|\partial_x\right|$, mean $\left|\partial_y\right|$, diagonal gradient, Laplacian energy), normalised and angle-encoded as $R_Y(\pi f_k)$ on six qubits $k=0,\dots,5$; an $L$-layer ansatz follows, each layer being per-qubit $R_Y$, ring CNOTs and per-qubit $R_Z$. The score is $P(1)$ of qubit 0, the loss is cross-entropy plus an $L_2$ term of $10^{-3}$, and the optimiser is COBYLA, which needs no gradients. With $L=2$ the parameter count is $2Lq=24$.

Measured on synthetic noisy patches, 48 training and 48 further test patches: training accuracy 93.8\%, test accuracy 91.7\%, test $P=0.955$, $R=0.875$.

The reading is direct: \textbf{on six features a VQC has the expressive power of a small classical classifier} and demonstrates no quantum advantage. The binding constraint is feature dimension, since angle encoding spends one qubit per feature; patch descriptors easily exceed twenty dimensions, at which point depth and noise dominate accuracy.

\subsection{A Hamiltonian-evolution criterion}
\label{sec:hamilton}

Li and Liang~\cite{li2020hamilton} treat each pixel as a closed two-state system with initial state $\left|0\right\rangle$, assemble a feature $f(\bar{x})\in\left[0,1\right]$ from neighbourhood grey-level differences, and build
\begin{equation}
H(t)=g(t)\,\bar{S},\qquad g(t)=e^{-t},\qquad \bar{S}=\frac{\hbar\pi}{2}f(\bar{x})\,\sigma_y ,
\label{eq:ham0}
\end{equation}
with $\sigma_y$ the Pauli matrix. Their Eq.~(16) writes $\frac{1}{2}i\hbar\pi f e^{-t}\left(\begin{smallmatrix}0&-1\\1&0\end{smallmatrix}\right)$, which is the same object, because $\left(\begin{smallmatrix}0&-1\\1&0\end{smallmatrix}\right)=-i\sigma_y$ and hence $i\left(\begin{smallmatrix}0&-1\\1&0\end{smallmatrix}\right)=\sigma_y$. Three steps give the closed-form solution.

\textbf{Step one: commutativity and the integral.} Since $\left[H(t),H(t')\right]=0$, the evolution operator has no time-ordering:
\begin{equation}
U(t)=\exp\!\left(-\frac{i}{\hbar}\int_0^{t}H(t')\,\mathrm{d}t'\right)
=\exp\!\left(-\frac{i}{\hbar}\,\bar{S}\int_0^{t}e^{-t'}\,\mathrm{d}t'\right).
\label{eq:ham1}
\end{equation}

\textbf{Step two: the phase for $t\to\infty$.} Because $\int_0^{\infty}e^{-t}\,\mathrm{d}t=1$, the exponent is $-\frac{i}{\hbar}\bar{S}=-\frac{i\pi}{2}f\sigma_y$.

\textbf{Step three: a single-qubit rotation.} With $R_y(\alpha)=e^{-i\alpha\sigma_y/2}$,
\begin{equation}
\left|\psi\right\rangle=U(\infty)\left|0\right\rangle=R_y\!\left(\pi f\right)\left|0\right\rangle
=\cos\frac{\pi f}{2}\left|0\right\rangle+\sin\frac{\pi f}{2}\left|1\right\rangle,
\qquad \left|\beta\right|^{2}=\sin^{2}\frac{\pi f}{2}.
\label{eq:ry}
\end{equation}
Equation~\eqref{eq:ry} is the whole content of the evolution: what the original calls ``a time-dependent Hamiltonian that avoids numerical solution'' is, in effect, the combination of $g(t)=e^{-t}$ and $\left[\bar{S},\bar{S}\right]=0$ collapsing a time-dependent evolution into one fixed-angle rotation.

The equivalence can be checked directly with Qiskit's \texttt{HamiltonianGate}: at $f=0.15$, $0.3$, $0.5$, $0.7$, $0.85$ and $1$ the simulator and \eqref{eq:ry} differ by at most $2.2\times10^{-16}$, and $f=1$ gives $\left|\beta\right|^{2}=1$, consistent with a full flip.

The reproduction uses the $256\times256$ cameraman image. For each of the nine feature vectors listed in Section 5.1 of the original one set of coefficients is trained: 24 random $48\times48$ windows (3.5\% of the frame, each containing both foreground and background), ridge regression per window, averaged; the threshold is chosen per method at maximum $F_1$ (single-image ODS convention), with classical Canny ($\sigma=1.4$) as reference. Results are in Table~\ref{tab:hamilton}.

\begin{table}[htbp]
\centering
\caption{Nine feature vectors reproduced on cameraman (reference: classical Canny, $\sigma=1.4$;
threshold chosen per method at maximum $F_1$)}
\label{tab:hamilton}
\footnotesize
\begin{tabularx}{\textwidth}{@{}Y r r r@{}}
\toprule
Feature vector & Sensitivity/\% & Specificity/\% & $F_1$ \\
\midrule
Sobel convolution matrix   & 50.2 & 96.3 & 0.510 \\
Prewitt convolution matrix & 59.9 & 93.8 & 0.504 \\
Roberts convolution matrix & 50.5 & 92.1 & 0.404 \\
LoG convolution matrix     & 38.1 & 38.3 & 0.083 \\
Laplacian convolution matrix & 30.1 & 93.7 & 0.288 \\
Curl of the grey-level matrix & 52.6 & 72.2 & 0.209 \\
Four-direction differences (their Eq.~(19)) & 27.9 & 91.8 & 0.241 \\
Gradient modulus           & 63.7 & 93.0 & 0.506 \\
Second difference of the gradient & 39.6 & 94.4 & 0.376 \\
\midrule
Classical Sobel (same reference and rule)   & 50.2 & 96.3 & 0.510 \\
Classical Prewitt (same reference and rule) & 59.9 & 93.8 & 0.504 \\
\bottomrule
\end{tabularx}
\end{table}

Three readings.

\textbf{First, the coincidence of the first two rows with the last two is not an accident.} $\sin^{2}\left(\pi f/2\right)$ is strictly increasing on $f\in\left[0,1\right]$, so thresholding $\left|\beta\right|^{2}$ at $T$ and thresholding the feature at
\begin{equation}
f_{T}=\frac{2}{\pi}\arccos\sqrt{1-T}
\label{eq:ft}
\end{equation}
are the same decision: the two ROC curves coincide point by point and no threshold separates their sensitivity and specificity. The claim that the quantum algorithm is 25\% more sensitive than classical Canny therefore cannot come from this construction --- it is not a new criterion but a monotone function of the classical feature. The reported 40\% sensitivity at 88\% specificity is simply another operating point on the same ROC curve, fixed by where Canny's own threshold sits, and has nothing to do with the quantum part.

\textbf{Second, the threshold rule of the original is unusable.} It takes the maximum of the trained-window output and normalises it. On edge pixels $\left|\beta\right|^{2}$ already approaches one, so that rule places the decision line on the brightest edge; reproduced this way, all nine feature vectors give zero sensitivity at $100\%$ specificity. What the rule lacks is a statement of how the normalisation and the window boundary are defined.

\textbf{Third, there is no resource advantage.} Pixels do not entangle: $N$ pixels are $N$ independent single qubits, requiring $N$ logical qubits or $N$ serial repetitions and exactly one $R_Y(\pi f)$ per pixel. For $256\times256$ that is 65536 gates and a serial depth of 65536. Feature extraction, thresholding and the decision all sit on the classical side, the quantum part is one rotation, so the pipeline is exactly classically simulable and costs the same $\Theta(N)$ as a classical difference.

One implementation observation: the coefficients trained on four-direction differences are
\[
\left(a_0,a_1,a_2,a_3,a_4\right)=\left(0.10,\ 0.02,\ -0.04,\ 0.02,\ -0.02\right),
\]
with negative weights left and right and positive weights up and down, so $f$ is closer to a directional second difference than to four gradient directions carried in parallel. Together with the evenness of $\sin^{2}$, since $\left|\beta\right|^{2}$ depends on $\left|f\right|$ only, the sign never enters the decision. The four directions are compressed into one scalar --- a limitation of the single-qubit degree of freedom rather than a design choice.

\begin{figure}[htbp]
\centering
\includegraphics[width=\textwidth]{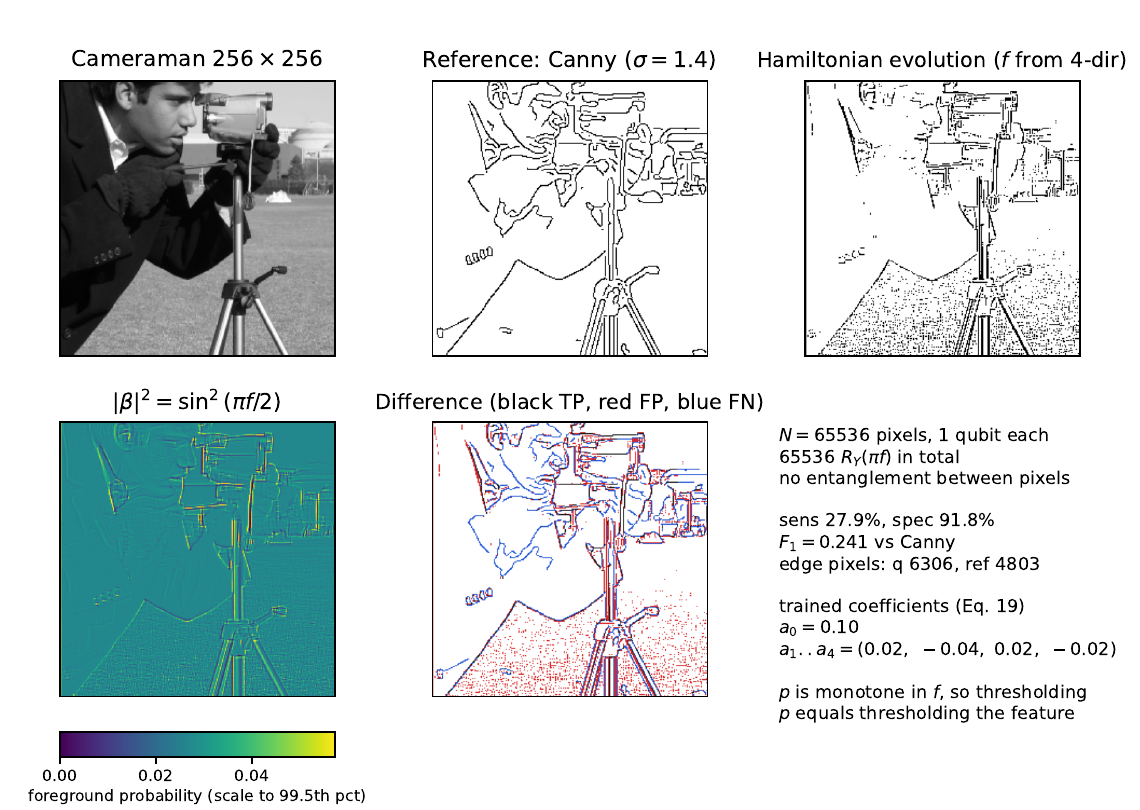}
\caption{The Hamiltonian-evolution criterion reproduced on cameraman. Top row, left to right: input
($256\times256$); reference (classical Canny, $\sigma=1.4$); edge map after evolving four-direction
differences through Eq.~\eqref{eq:ry}. Bottom row: foreground probability $\left|\beta\right|^{2}=\sin^{2}\left(\pi f/2\right)$;
difference map (black TP, red FP, blue FN); per-pixel resource and trained coefficients.
Sensitivity $27.9\%$, specificity $91.8\%$, $F_1=0.241$ against the reference; 65536 pixels, one qubit
each, 65536 $R_Y(\pi f)$ in total.}
\label{fig:hamilton}
\end{figure}

\begin{figure}[htbp]
\centering
\includegraphics[width=\textwidth]{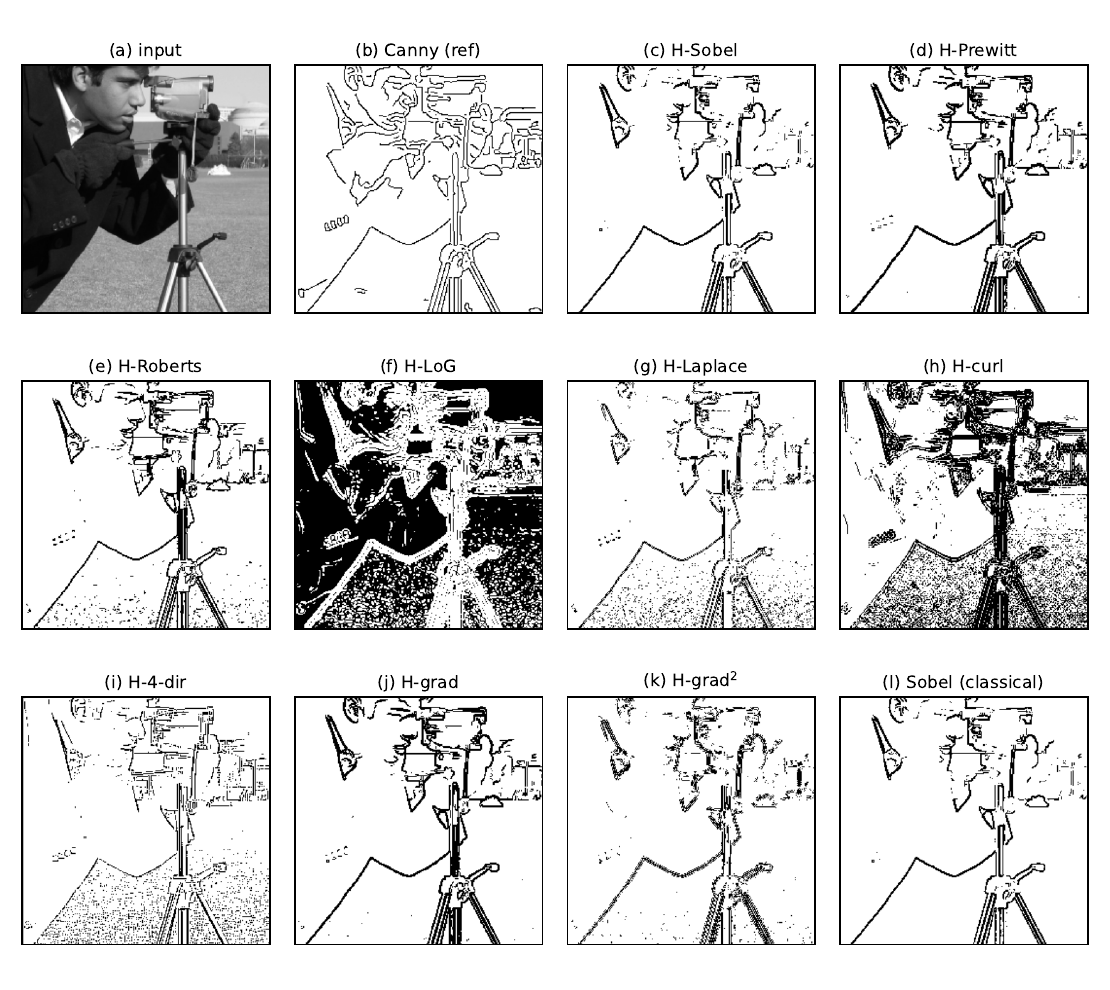}
\caption{Eleven algorithms on one image (cameraman, $256\times256$). (a) input; (b) classical Canny
($\sigma=1.4$), the reference; (c)--(k) nine Hamiltonian feature vectors evolved through $R_Y(\pi f)$
and thresholded at their own optimum; (l) classical Sobel. (c) and (l) are identical pixel by pixel;
(c), (d) and (j) are closest to the reference; (f) and (h) degenerate into speckle because the
distribution of $\left|f\right|$ does not match the binary reference.}
\label{fig:hamcmp}
\end{figure}

Figure~\ref{fig:hamcmp} places eleven results on the same cameraman frame side by side: the nine Hamiltonian features, each thresholded at its own optimum, plus classical Canny as reference and classical Sobel, eleven panels in the $4\times3$ layout of Figs.~6--13 of the original, so that each panel can be checked cell by cell against~\cite{li2020hamilton}. Three differences are visible at once: H-Sobel and classical Sobel are identical pixel by pixel (the two rows of Table~\ref{tab:hamilton} agree); LoG and curl degenerate into speckle over the whole frame ($F_1=0.083$ and $0.209$, because the distribution of $\left|f\right|$ does not match the binary reference); and the four-direction panel is dotted with isolated points in the flat sky region, where the trained linear combination returns an $f$ close to the background level.

What this route gets right is the framing: the threshold is explicitly a measurement and the decision is a probability of a state, which is closer to a testable algorithm than papers that only draw circuits. What it leaves unsaid is the sentence that matters --- \textbf{where the quantum part sits}. If the evolution is a single $R_Y$, the criterion is equivalent to a classical monotone scorer and no quantum resource takes part in the decision.

\subsection{The resource ledger and the claims it settles}
\label{sec:ledger}

\begin{table}[htbp]
\centering
\caption{Circuit-level resources of the stages of quantum edge extraction (Qiskit 2.6.2; instances $4\times4$--$8\times8$; the $32\times32$ case carries gate/depth counts only, no state-vector simulation)}
\label{tab:ledger}
\small
\footnotesize
\setlength{\tabcolsep}{4pt}
\begin{tabularx}{\textwidth}{@{}Y l r r r Y@{}}
\toprule
Stage & Instance & Qubits & Gates & Depth & Cost character \\
\midrule
NEQR preparation & $8\times8$, $q=8$ & 14 & 636 & 368 & $\Theta(N\log N)$ \\
Quantum Sobel & $4\times4$, $q=4$, $T=6$ & 17 & 165 & 114 & arithmetic $O(p\log p)$ \\
Dilation & $8\times8$ binary & 11 & 459 & 190 & $O(1)$/pixel \\
Erosion & $8\times8$ binary & 11 & 455 & 186 & $O(1)$/pixel \\
Haar (amplitude) & $N=8$ & 3 & $6+1$ & 5 & $O(\log N)$, state given \\
Grover ($M=4$, $k=1$) & $4\times4$ & 4 & 51 & 24 & $O(\sqrt{N/M})$ queries \\
VQC (6 features, 24 parameters) & 48 patches & 6 & --- & --- & 1 simulation/eval \\
\bottomrule
\end{tabularx}
\end{table}

Seven claims recur in the literature and in expository articles; each is checked against the ledger:

\begin{enumerate}[label=(\arabic*),leftmargin=2.2em]
\item \emph{``an $n\times n$ image needs only $2n$ qubits''} --- true in the storage sense only: the colour register adds $q$ qubits under NEQR, and FRQI trades that saving for read-out (\S\ref{sec:qrep}). Confusing ``storage $O(\log N)$'' with ``processing $O(\log N)$'' is the common error.
\item \emph{``one circuit application computes the gradient of every pixel''} --- the arithmetic does act on all positions at once, but \textbf{a measurement returns one sample}; rebuilding the edge map of $N$ pixels costs $\Theta(N)$ shots. Superposition gives simultaneous evolution, not simultaneous read-out.
\item \emph{``exponential speed-up''} --- it holds only in oracle query models (Grover, BQP) or specific linear-algebra problems, and always presupposes that the data are already loaded; loading is $\Theta(N)$ and read-out is $\Omega(N)$ (\S\ref{sec:qgrover}).
\item \emph{``quantum Sobel beats classical Sobel''} --- on the same $4\times4$ image the two agree exactly ($F_1=1.000$), while the quantum version spends 165 gates (measurement excluded) against 16 additions classically; on NISQ hardware decoherence and gate error make the quantum version less accurate (\S\ref{sec:qsobel}).
\item \emph{``the wavelet transform needs only $\log N$ gates''} --- true for an amplitude-encoded state; the preparation itself is $\Theta(N)$ and sits outside the count (\S\ref{sec:qwave}).
\item \emph{``Grover gives a quadratic speed-up''} --- true inside the abstract query model, provided the phase oracle exists (backed by the BBBV lower bound, the $\sqrt N$ is optimal there); for images the oracle costs $M$ multi-controlled gates and presupposes knowing where the edges are, so end-to-end it still reduces to a prior classical detection (\S\ref{sec:qgrover}).
\item \emph{``a Hamiltonian design gives a sharper edge criterion''} --- if the evolution is a single $R_Y(\pi f)$ the criterion is a monotone function of the classical feature and the ROC curves coincide (the Sobel rows and the classical rows of Table~\ref{tab:hamilton} are identical); ``25\% more sensitive'' is a different operating point (\S\ref{sec:hamilton}).
\end{enumerate}

\subsection{How the quantum literature reads against these numbers}
\label{sec:strands}

The literature splits into five strands.

\emph{Direct translation of representation and operator.} NEQR/FRQI implementations of Sobel, Prewitt, LoG and Canny, represented by the eight-direction Sobel~\cite{liu2023sobel8} and by survey work on quantum image processing~\cite{mastriani2020}. They inherit $\Theta(N\log N)$ preparation, so their complexity is of the classical order with a much larger constant.

\emph{Real-hardware verification.} Yao et al.~\cite{yao2018} performed quantum image edge detection on a nuclear magnetic resonance processor, one of the few sources of experimental data; the size is limited by qubit count.

\emph{NISQ hybrid pipelines.} Geng et al.~\cite{geng2022} combine a classical front end with a quantum back end and accept that current hardware handles small images only; the route is pragmatic but its accuracy is limited by sample size rather than by the circuit.

\emph{Minimal-gate constructions.} Cavalieri and Maio~\cite{cavalieri2020} reduce the gate count of the detection circuit and argue for ``the fewest quantum resources that still decide''; useful for the arithmetic, silent about loading.

\emph{Hamiltonian-design criteria.} Li and Liang~\cite{li2020hamilton} do not encode the whole frame; they build a two-state Hamiltonian per pixel and use the evolution probability as the criterion. The physical picture is clear, but as \S\ref{sec:hamilton} shows, a single-qubit rotation has the same ROC curve as the classical feature it consumes.

All five share the three bottlenecks quantified in \S\ref{sec:ledger}: preparation, read-out and oracle construction.

\section{Discussion}
\label{sec:disc}

\subsection{Choosing an algorithm}

The selection guide is written as constraints rather than as a ranking, because the ranking changes
with the constraint.

\begin{table}[htbp]
\centering
\caption{Selection guide by constraint}
\label{tab:guide}
\small
\begin{tabularx}{\textwidth}{@{}Y Y Y@{}}
\toprule
Constraint & Recommended & Reason \\
\midrule
Single-pixel edges, general images & Canny & best FOM/width compromise; hysteresis suppresses weak clutter \\
Embedded, no floating point & Sobel/Scharr + NMS & integer kernels, 24~ms, adequate after threshold calibration \\
Strong illumination variation & phase congruency & invariant to global gain (3598 vs 153 edge pixels at 0.35 gain) \\
Width and noise both critical & ISEF & exponential kernel, $O(1)$ recursion, highest BSDS precision here \\
Need edge type (step vs blur) & wavelet modulus maxima & Lipschitz exponent separates the two \\
Piecewise-smooth reconstruction & PM + Canny & continuity at the cost of 578~ms \\
Binary/topological structure & morphology + watershed & 7.9~ms, region-level output \\
Sub-pixel metrology & parabolic/Hessian fit & 0.058~px mean error in validation \\
\bottomrule
\end{tabularx}
\end{table}

\subsection{What should be reported}

The review process that preceded this version produced a list worth keeping. Six items are
mandatory in any edge-detection paper that reports numbers:

\begin{enumerate}[label=\arabic*),leftmargin=2.2em]
\item \textbf{The threshold rule}: absolute, relative to the maximum, or a quantile. Thresholds set by
quantile make all first-order operators indistinguishable (Table~\ref{tab:firstorder}).
\item \textbf{The matching rule}: many-to-one or one-to-one, and the tolerance in pixels. The ceiling
of Pratt's FOM is $1/K$ under one-to-one matching (Remark~\ref{rem:fom}).
\item \textbf{The width convention}: pixel counts and densities must be reported separately, since
zero-crossing detectors are two-sided by construction.
\item \textbf{The implementation provenance}: hand-written versus \texttt{cv2.Canny} differ in
sub-pixel NMS and in gradient quantization; state which one produced the number.
\item \textbf{The post-processing chain}: NMS, thinning, hysteresis, connected-component filtering.
The BSDS score is decided as much by these as by the detector.
\item \textbf{The hardware and timing protocol}: single-thread wall clock, warm cache, image size.
\end{enumerate}

\subsection{Limitations}

Four limitations are stated explicitly. (i) The BSDS protocol here is an approximation of SEval
(no thinning before matching, union ground truth); the 0.001 agreement on Canny is evidence but not
proof of equivalence, and the numbers should be read as internally consistent rather than as
leaderboard entries. (ii) Phase congruency and wavelet maxima were not run on the full 200 images
(3.3~s and 0.23~s per image respectively), so Table~\ref{tab:bsds} is not exhaustive. (iii) No
learning-based model was trained; the comparison with HED/RCF/PiDiNet/EDTER uses published values
under their own protocols, which is exactly the kind of cross-paper comparison this review warns
against elsewhere---so it is presented as a magnitude reference only. (iv) Pixel-level quantum results
stop at $8\times8$ (four bits per pixel); at $32\times32$ only circuit-level counts are reported,
because a joint-encoding Sobel there would need about 27 qubits (a $2^{27}$-amplitude state vector,
2.1~GB) plus $\Theta(N)$ samples for read-out. The end-to-end quantum conclusion is thus analytic
plus small-instance verified, not a measurement at scale.

\section{Conclusion}

Edge extraction has one model (the step of \eqref{eq:step}), one criterion pair (detection and
localization), and one unavoidable trade-off (scale). Everything else---eight classical families,
six learned detectors, four quantum circuit families---is an implementation of that trade-off under
different constraints.

Three quantitative statements summarize the paper. The product $\mathrm{SNR}\cdot\mathrm{Loc}$ of
Canny's optimal filter is \emph{independent of scale} ($C_0\approx0.921$), so scale selection cannot
be an optimization of that product but must be driven by the single-response and minimum-contrast
constraints. Pratt's figure of merit has a ceiling $1/K$ under one-to-one matching, so a low score
may mean a different convention rather than a worse detector. And quantum edge extraction is limited
at both ends: preparation is $\Theta(N\log N)$ in gates, read-out is $\Omega(N)$ in measurements, while
search is optimally $\sqrt{N}$---the three together place the end-to-end complexity at the classical
order, under the pixel-wise reconstruction premise. None of this makes quantum edge extraction worthless; it locates where a genuine advantage
could appear: cheap preparation (QRAM or native quantum data), local operators, and read-out of
positions rather than grey levels.

\appendix

\section{Proofs}
\label{app:proofs}

\subsection*{A.1 Proof of Proposition~\ref{prop:c0}}

For $f(x)=A H(-x)$ one has $f(-x)=A H(x)$ and $f'(-x)=A\delta(x)$. Hence
\[
\int_{-\infty}^{0}g_\sigma(x)\,\mathrm{d}x
=\int_{0}^{\infty}\frac{x}{\sigma^{2}}e^{-x^{2}/2\sigma^{2}}\mathrm{d}x
=\left[-e^{-x^{2}/2\sigma^{2}}\right]_{0}^{\infty}=1 ,
\]
\[
\left\|g_\sigma\right\|_{2}^{2}=\int_{-\infty}^{\infty}\frac{x^{2}}{\sigma^{4}}
e^{-x^{2}/\sigma^{2}}\mathrm{d}x=\frac{\sqrt{\pi}}{2\sigma},
\qquad
g_\sigma'(0)=-\frac{1}{\sigma^{2}},
\]
\[
\left\|g_\sigma'\right\|_{2}^{2}=\int_{-\infty}^{\infty}\frac{1}{\sigma^{4}}
\left(1-\frac{x^{2}}{\sigma^{2}}\right)^{2}e^{-x^{2}/\sigma^{2}}\mathrm{d}x
=\frac{3\sqrt{\pi}}{4\sigma^{3}} .
\]
Substituting into \eqref{eq:snr} and \eqref{eq:loc},
\[
\mathrm{SNR}=\frac{A\sqrt{\sigma}}{n_0}\left(\frac{2}{\sqrt{\pi}}\right)^{1/2},\qquad
\mathrm{Loc}=\frac{A}{n_0}\sigma^{-1/2}\left(\frac{4}{3\sqrt{\pi}}\right)^{1/2},
\]
and the product is
\[
C_0=\sqrt{\frac{8}{3\pi}}=0.9213\ldots\approx0.921 .
\]
Since $\sigma^{1/2}\cdot\sigma^{-1/2}=1$, the product does not depend on $\sigma$. \hfill$\square$

\subsection*{A.2 Proof of Proposition~\ref{prop:gauss}}

Translation invariance makes $\Phi_\sigma$ a convolution operator, rotation invariance makes its
Fourier transform radial, so $\hat\Phi_\sigma(\omega)=\hat\phi_\sigma(|\omega|)$ with
$\hat\phi_\sigma(0)=1$. The semigroup property gives
\[
\hat\phi_{\sigma_1}\hat\phi_{\sigma_2}=\hat\phi_{\sqrt{\sigma_1^2+\sigma_2^2}},
\]
whose only continuous solutions in $\sigma^2$ are $\hat\phi_\sigma(\omega)=e^{-\lambda(\sigma)|\omega|^{p}}$
with $\lambda(\sigma)=c\sigma^{2}$ (taking $\sigma_1=\sigma_2$ and comparing orders). Causality
(no new extrema as $\sigma$ increases) excludes $p\ne2$: for $p<2$ the kernel has heavier tails than
Gaussian and produces new extrema, for $p>2$ it has a compactly supported Fourier transform and violates
the ordering constraint; the admissible case is $p=2$, i.e. $\hat\phi=e^{-c\sigma^{2}|\omega|^{2}}$,
which is a Gaussian, and $\partial L/\partial\sigma=\sigma\nabla^2L$ follows by differentiating
$\hat L=\hat\phi\hat I$ in $\sigma$. \hfill$\square$

\subsection*{A.3 Proof of Remark~\ref{rem:fom}}

Let $N_I$ ideal points each be hit by $K$ detections with $d=0$. Then $N_A=KN_I$ and the sum in
\eqref{eq:fom} equals $N_A$, so $\mathrm{FOM}=N_A/\max(N_I,N_A)=1$. Under one-to-one matching at most
$N_I$ detections are paired, hence at most $N_I$ unit contributions against $N_A=KN_I$ detections:
$\mathrm{FOM}\le N_I/N_A=1/K$. \hfill$\square$

\subsection*{A.4 Proof of Proposition~\ref{prop:dog}}

Since $\partial_sG_s=s\nabla^2G_s$ (the heat equation of Proposition~\ref{prop:gauss}),
\[
G_\sigma-G_{k\sigma}=-\int_{\sigma}^{k\sigma}\partial_sG_s\,\mathrm{d}s
=-\int_{\sigma}^{k\sigma}s\nabla^{2}G_s\,\mathrm{d}s
=-(k-1)\sigma^{2}\nabla^{2}G_\sigma+\mathrm{O}\!\left((k-1)^{2}\sigma^{3}\partial_s\nabla^2G_s\right).
\]
Both sides are proportional to $\nabla^2G_\sigma$ to leading order, so their zero sets coincide to
first order; the calibration factor is $(k-1)\sigma^2$, equal to $0.6\sigma^2$ at $k=1.6$. \hfill$\square$

\subsection*{A.5 Proof of Proposition~\ref{prop:pm}}

Write \eqref{eq:pm} in one dimension, $I_t=(c(I_x)I_x)_x=cI_{xx}+c'(I_x)I_x^2$, i.e.
$I_t=(c+\xi c')I_{xx}$ with $\xi=|I_x|$. Insert the mode $e^{i\omega x+\lambda t}$:
\[
\lambda=-D(\xi)\,\omega^{2},\qquad D(\xi)=c(\xi)+\xi c'(\xi).
\]
Thus $D>0$ gives decay of all modes (forward diffusion, well posed), $D<0$ gives growth of high
frequencies (backward diffusion, ill posed). For $c=e^{-\xi^2/K^2}$,
$c'=-2\xi c/K^2$ and $D=c(1-2\xi^2/K^2)$, vanishing at $\xi_c=K/\sqrt2$; for
$c=1/(1+(\xi/K)^2)$, $c'=-2\xi/(K^2(1+(\xi/K)^2)^2)$ and $D=(1-(\xi/K)^2)/(1+(\xi/K)^2)^2$, vanishing
at $\xi_c=K$. Writing the discrete difference in \eqref{eq:pm-disc} backwards replaces $D$ by $-D$,
which puts every pixel with $\xi>0$ in the ill-posed branch. \hfill$\square$

\subsection*{A.6 BBBV and read-out bounds}

Proposition~\ref{prop:bbbv} is the BBBV theorem: the success probability of $k$ oracle calls is
bounded by $\mathrm{O}\!\left(k^2/N\right)$ for the appropriate polynomial method / hybrid argument,
so $k=\Omega(\sqrt N)$ is necessary. Corollary~\ref{cor:opt} follows because Grover's
$k_{\mathrm{opt}}\asymp\frac{\pi}{4}\sqrt{N/M}$ matches the lower bound up to a constant (at $M=1$, $\Omega(\sqrt N)$).
Proposition~\ref{prop:readout}: by the Holevo bound the accessible classical information in a $q$-bit colour register is at most $q$ bits, so take $b\le q$ bits per pixel; hence $N$ pixels
need at least $Nq/b=\Omega(N)$ measurements, and this bound is independent of how the arithmetic
is organized. \hfill$\square$

\section{Scripts and reproduction}
\label{app:scripts}

All 25 algorithm scripts (14 classical, q01--q11 quantum), together with the shared
\texttt{common.py}, \texttt{qcommon.py} and the paper-fetching \texttt{fetch\_refs.py}, total 28
Python files in \texttt{code/classical} and \texttt{code/quantum}; each is standalone, writes
its figures to \texttt{fig/} and prints its numbers to stdout.

\begin{table}[htbp]
\centering
\caption{Classical scripts (code/classical)}
\label{tab:scripts}
\scriptsize
\setlength{\tabcolsep}{4pt}
\begin{tabularx}{\textwidth}{@{}Y Y Y@{}}
\toprule
File & Content & Output \\
\midrule
\texttt{01\_gradient\_operators.py} & Roberts, Prewitt, Sobel, Scharr, central difference & fig01, Table~\ref{tab:firstorder} \\
\texttt{02\_laplacian\_log\_dog.py} & Laplacian, LoG, DoG, Marr--Hildreth & fig02 \\
\texttt{03\_canny\_from\_scratch.py} & four-stage Canny, sub-pixel NMS & fig03, OpenCV comparison \\
\texttt{04\_shen\_castan\_isef.py} & ISEF recursion, $p$ sensitivity & fig04 \\
\texttt{05\_phase\_congruency.py} & log-Gabor quadrature pair, low-light test & fig05, fig05b \\
\texttt{06\_wavelet\_modulus\_maxima.py} & \`a trous modulus maxima, Lipschitz fit & fig06 \\
\texttt{07\_anisotropic\_diffusion.py} & PM, sign trap, two coefficients & fig07 \\
\texttt{08\_morphological\_edges.py} & Beucher gradient, top-hat, watershed & fig08 \\
\texttt{09\_subpixel\_steger.py} & parabolic fit, circle validation & fig09 \\
\texttt{10\_learning\_based\_inference.py} & ONNX/torch entry points (\texttt{--weights}) & fig10 \\
\texttt{11\_evaluation\_bsds.py} & PR/FOM utilities on a small set & numbers \\
\texttt{12\_compare\_all.py} & eight families, timing and density table & fig12, Table~\ref{tab:classic} \\
\texttt{13\_bsds500\_benchmark.py} & earlier matcher (kept for the pitfall) & numbers \\
\texttt{14\_bsds500\_eval.py} & BSDS500 ODS/OIS/AP, PR curves & fig13, Table~\ref{tab:bsds} \\
\bottomrule
\end{tabularx}
\end{table}

\begin{table}[htbp]
\centering
\caption{Quantum scripts (code/quantum)}
\label{tab:qscripts}
\scriptsize
\setlength{\tabcolsep}{4pt}
\begin{tabularx}{\textwidth}{@{}Y Y Y@{}}
\toprule
File & Content & Output \\
\midrule
\texttt{qcommon.py} & NEQR and FRQI preparation, read-out helpers & -- \\
\texttt{q01\_encoding.py} & FRQI vs NEQR, qubit and gate counts & Table~\ref{tab:neqr} \\
\texttt{q02\_qsobel.py} & joint encoding, QFT adder, window comparator & fig\_q02, $F_1=1.000$ \\
\texttt{q03\_qmorph.py} & dilation and erosion circuits & 459/455 gates \\
\texttt{q04\_qhaar.py} & amplitude-encoded Haar & error $5.5\times10^{-17}$ \\
\texttt{q05\_grover.py} & oracle + diffusion, NEQR counter-example & $P=1.000$ \\
\texttt{q06\_vqc.py} & parameter-shift VQC on $3\times3$ patches & accuracy 93.8/91.7\% \\
\texttt{q07\_resources.py} & full ledger & Table~\ref{tab:ledger} \\
\texttt{q08\_compare\_classical.py} & quantum edge map vs classical, $F_1$ & fig14, \S\ref{sec:qcmp} \\
\texttt{q09\_scaling.py} & NEQR preparation up to $32\times32$ & Table~\ref{tab:neqr} \\
\texttt{q10\_hamiltonian.py} & Hamiltonian criterion on cameraman, nine features & fig16, Table~\ref{tab:hamilton} \\
\texttt{q11\_compare\_all\_classical\_quantum.py} & joint classical--quantum comparison summary & summary numbers \\
\bottomrule
\end{tabularx}
\end{table}

Reproduction, four passes, and the reason the fourth is needed:

\begin{lstlisting}[language=bash, caption={Compilation and benchmark commands}, label={lst:cmd}]
xelatex edge_extraction_review_en.tex
bibtex  edge_extraction_review_en
xelatex edge_extraction_review_en.tex
xelatex edge_extraction_review_en.tex

python code/classical/12_compare_all.py
python code/classical/14_bsds500_eval.py --bsds data/BSR
python code/quantum/q07_resources.py
python code/quantum/q09_scaling.py
python code/quantum/q10_hamiltonian.py
python code/quantum/q08_compare_classical.py
\end{lstlisting}

\section{Implementation pitfalls}
\label{app:pitfalls}

The following eight items each cost real debugging time; they are listed because they are invisible
in the final figures.

\begin{enumerate}[label=P\arabic*.,leftmargin=3.2em]
\item \textbf{Diffusion sign.} Writing $I_{i,j}-I_{p,q}$ instead of $I_{p,q}-I_{i,j}$ turns diffusion
into anti-diffusion (flat-region standard deviation 0.096 $\to$ 0.236). See Proposition~\ref{prop:pm}.
\item \textbf{Colour-register wraparound.} With $q$-bit colour used for both data and differences,
negative differences wrap modulo $2^{q}$; enforce $2^{q-1}>\max|f(i)-f(j)|$.
\item \textbf{Connected-component deduplication in the BSDS matcher.} One label per boundary gives
ODS 0.003 instead of 0.639; match pixel-wise within tolerance.
\item \textbf{Missing quadrature pair in phase congruency.} Using only the real part of the log-Gabor
filter yields $\mathrm{PC}\equiv1$ and a flooded image; build the Hilbert pair.
\item \textbf{Circular convolution at the borders.} FFT-based filtering without mirror padding produces
wrap-around edges; pad by at least the filter support.
\item \textbf{Plateau in sub-pixel fitting.} Selecting maxima with $>$ instead of $\ge$ makes $\hat t=0$
on symmetric edges, i.e. a constant 0.5~px error that looks like a perfect fit on synthetic data.
\item \textbf{Wrong amplitude normalization in cross-scale wavelet tracking.} Without a
$\sigma/\sigma_0$ compensation the fitted Lipschitz exponent is $-0.82$ rather than $+0.2$.
\item \textbf{\texttt{cv2.Canny} threshold semantics.} Its 8-bit L1 gradient quantization means the
same integer thresholds correspond to different densities; calibrate by density, not by threshold.
\end{enumerate}

\end{document}